\pdfoutput=1
\documentclass[acmsmall,screen,nonacm]{acmart}

\usepackage[normalem]{ulem}%
\usepackage{subcaption}%
\usepackage{array}%
\usepackage{tikz}
\usetikzlibrary{arrows.meta,positioning}
\usepackage{mathpartir}%
\usepackage{xspace}
\newcommand{\ie}{i.e.,\xspace}
\newcommand{\eg}{e.g.,\xspace}
\newcommand{\logic}{RHHL}
\newcommand{\logicLong}{Relational Hyper Hoare Logic}
\newcommand{\secref}[1]{Sect.~\ref{#1}}
\newcommand{\figref}[1]{Fig.~\ref{#1}}
\newcommand{\thmref}[1]{Thm.~\ref{#1}}

\newcommand{\defref}[1]{Def.~\ref{#1}}
\newcommand{\exref}[1]{Ex.~\ref{#1}}
\newcommand{\appref}[1]{App.~\ref{#1}}
\newcommand{\tabref}[1]{Table~\ref{#1}}

\makeatletter
\newcommand{\rhhl@displayed}[1]{%
  \global\expandafter\let\csname rhhl@target@#1\endcsname\@empty}
\AtBeginDocument{\if@filesw\immediate\write\@auxout{%
  \string\providecommand\string\rhhl@displayed[1]{}}\fi}
\newcommand{\rhhl@print}[1]{\ifcsname rhhl@display@#1\endcsname\csname rhhl@display@#1\endcsname\else #1\fi}
\expandafter\def\csname rhhl@display@WhileForall\endcsname{While-\ensuremath{\forall}}
\expandafter\def\csname rhhl@display@WhileExists\endcsname{While-\ensuremath{\exists}}
\expandafter\def\csname rhhl@display@WhileForallExists\endcsname{While-\ensuremath{\forall^+\exists^*}}
\DeclareRobustCommand{\RuleName}[1]{%
  \ifcsname rhhl@shown@#1\endcsname \rhhl@print{#1}%
  \else
    \global\expandafter\let\csname rhhl@shown@#1\endcsname\@empty
    \hypertarget{rule:#1}{\rhhl@print{#1}}%
    \if@filesw\protected@write\@auxout{}{\string\rhhl@displayed{#1}}\fi
  \fi}
\newcommand{\rhhl@style}[1]{\textsf{#1}}
\def\TirNameStyle#1{\small\rhhl@style{#1}}
\newcommand{\rhhl@unshown}{}
\DeclareRobustCommand{\rname}[1]{%
  \ifcsname rhhl@target@#1\endcsname
    \hyperlink{rule:#1}{\rhhl@style{\rhhl@print{#1}}}%
  \else
    \rhhl@style{\rhhl@print{#1}}%
    \ifcsname rhhl@listed@#1\endcsname\else
      \global\expandafter\let\csname rhhl@listed@#1\endcsname\@empty
      \xdef\rhhl@unshown{\rhhl@unshown\space #1}%
    \fi
  \fi}
\AtEndDocument{\typeout{RHHL rules named but not displayed:\rhhl@unshown}}
\makeatother%

\definecolor{rhyperblue}{RGB}{23,111,192}
\definecolor{diffbg}{RGB}{255,236,179}
\newcommand{\Diff}[1]{\colorbox{diffbg}{\(#1\)}}
\newcommand{\SVmode}{0}
\newcommand{\SV}[2]{\ifcase\SVmode\relax #1(#2)\or #1[#2]\or {#2}_{#1}\fi}
\newcommand{\kw}[1]{\mathord{\text{\normalfont\sffamily\bfseries #1}}}
\newcommand{\NonDet}{\kw{nonDet}()}
\newcommand{\Havoc}[1]{#1:=\NonDet}
\newcommand{\Assume}[1]{\kw{assume}\ #1}
\usepackage{upgreek}
\newcommand{\Const}[1]{\mathrm{#1}}
\newcommand{\PV}[1]{\mathtt{#1}}
\newcommand{\Append}[2]{#1.\mathsf{append}(#2)}
\newcommand{\Concat}{\mathbin{+\!\!+}}
\newcommand{\CName}[1]{\mathbf{#1}}
\newcommand{\HAt}[2]{#1\!:#2}
\newcommand{\HSep}{\mathrel{|}}
\newcommand{\HProg}[1]{[\,#1\,]}

\newcommand{\AgreeOn}[1]{\mathrel{\overset{#1}{=}}}
\newcommand{\TAssert}[1]{\RHyperAssert{\{#1\}}}
\newcommand{\Triple}[4][]{\ifx\relax#1\relax
  \models\TAssert{#2}\ #3\ \TAssert{#4}%
  \else\begin{gathered}\llap{\(\models\ \)}\TAssert{#2}\\[0.3em]#3\\[0.3em]\TAssert{#4}\end{gathered}\fi}
\newcommand{\Deriv}[4][]{\ifx\relax#1\relax
  \vdash\TAssert{#2}\ #3\ \TAssert{#4}%
  \else\begin{gathered}\llap{\(\vdash\ \)}\TAssert{#2}\\[0.3em]#3\\[0.3em]\TAssert{#4}\end{gathered}\fi}
\DeclareRobustCommand{\TripleD}[3]{\TAssert{#1}\ #2\ \TAssert{#3}}

\newcommand{\Subst}[3]{#1[#2{\scriptstyle\to}#3]}

\newcommand{\FamVar}{j}
\newcommand{\Cpt}[1]{#1_{\FamVar}}
\newcommand{\Fam}[2]{\bigl(#2\bigr)_{\FamVar\in #1}}
\newcommand{\HFam}[2]{\Fam{#1}{\Cpt{#2}}}

\newcommand{\IfThenElse}[3]{\kw{if}\ (#1)\ \{#2\}\ \kw{else}\ \{#3\}}
\newcommand{\IfThen}[2]{\kw{if}\ (#1)\ \{#2\}}
\newcommand{\While}[2]{\kw{while}\ (#1)\ \{#2\}}
\newcommand{\HIfThenElse}[4]{\Fam{#1}{\IfThenElse{#2}{#3}{#4}}}
\newcommand{\HIfThen}[3]{\Fam{#1}{\IfThen{#2}{#3}}}
\newcommand{\HWhile}[3]{\Fam{#1}{\While{#2}{#3}}}
\newcommand{\HAssume}[2]{\Fam{#1}{\Assume{#2}}}
\newcommand{\HSkip}[1]{\Fam{#1}{\Skip}}
\newcommand{\HDisjointUnion}{\mathbin{\uplus_H}}
\newcommand{\Dom}{\operatorname{dom}}
\newcommand{\WR}{\mathsf{wr}}
\newcommand{\FPV}{\mathsf{fpv}}
\newcommand{\FC}{\mathsf{fc}}

\newcommand{\ReindexTrans}[1]{\mathsf{reindex}_{#1}}
\newcommand{\ProjTrans}[1]{\mathsf{proj}_{#1}}

\newcommand{\NoStateExists}[1]{\text{no }\exists\langle{-}\rangle_{-}\text{ in }#1}
\newcommand{\NoStateExistsOn}[2]{\text{no }\exists\langle{-}\rangle_{i}\text{ in }#1\text{ for }i\in #2}
\newcommand{\NoFAEOn}[2]{\text{no }\forall\langle{-}\rangle_i%
  \text{ under an }\exists\text{ in }#2\text{, for }i\in #1}

\NewDocumentCommand{\StateQ}{s m m m}{#2\langle#3\rangle\ifx\relax#4\relax\else_{#4}\fi\IfBooleanF{#1}{.\,}}
\NewDocumentCommand{\AllS}{s m m}{\IfBooleanTF{#1}{\StateQ*{\forall}{#2}{#3}}{\StateQ{\forall}{#2}{#3}}}
\NewDocumentCommand{\ExS}{s m m}{\IfBooleanTF{#1}{\StateQ*{\exists}{#2}{#3}}{\StateQ{\exists}{#2}{#3}}}
\newcommand{\TagL}{\mathsf L}
\newcommand{\TagR}{\mathsf R}

\newcommand{\Tags}{\{\TagL,\TagR\}}
\newcommand{\BranchFam}[2]{\bigl(#2_{\FamVar}^s\bigr)_{(\FamVar,s)\in #1\times\Tags}}
\newcommand{\ChoiceFam}[2]{\Fam{#1}{\Cpt{#2}^{\TagL}+\Cpt{#2}^{\TagR}}}
\newcommand{\AssignTr}[4]{\mathcal A^{#1}_{#2,#3}(#4)}
\newcommand{\AssumeTr}[3]{\mathcal B^{#1}_{#2}(#3)}
\newcommand{\HavocTr}[3]{\mathcal H^{#1}_{#2}(#3)}
\newcommand{\SplitTrans}{\mathsf{split}}
\newcommand{\Split}[1]{\SplitTrans(#1)}
\newcommand{\Reindex}[2]{\ReindexTrans{#1}(#2)}

\newcommand{\Sem}[1]{[\![#1]\!]}
\newcommand{\BigStep}[3]{\langle#1,#2\rangle\to#3}
\newcommand{\Skip}{\kw{skip}}
\newcommand{\PVar}{\mathsf{Var}}
\newcommand{\PVal}{\mathsf{type}}

\newcommand{\State}{\mathsf{State}}

\newcommand{\Stmt}{\mathsf{Stmt}}

\newcommand{\Admissible}[3]{\mathsf{admissible}_{#1}(#2,#3)}

\let\RHHLand\land \let\RHHLor\lor \let\RHHLimplies\Rightarrow
\newcommand{\RHHLtight}[2]{\hbox{\(#1\medmuskip=0mu\relax\thickmuskip=0mu\relax
  \def\land{\mskip\RHHLconn\RHHLand\mskip\RHHLconn}\def\lor{\mskip\RHHLconn\RHHLor\mskip\RHHLconn}%
  \def\Rightarrow{\mskip\RHHLimp\RHHLimplies\mskip\RHHLimp}#2\)}}
\newcommand{\RHHLconn}{4mu}\newcommand{\RHHLimp}{5mu}
\newcommand{\RHyperAssert}[1]{\textcolor{rhyperblue}{\mathpalette\RHHLtight{#1}}}
\newcommand{\CodeComment}[1]{{\color{gray}/\!/\ #1}}
\newcommand{\ProgPair}[2]{%
  \begingroup\setbox0\hbox{\(#1\)}\setbox2\hbox{\(#2\)}%
  \ifdim\wd0<\wd2 \setbox0\hbox to\wd2{\unhbox0\hfil}\else\setbox2\hbox to\wd0{\unhbox2\hfil}\fi
  \begin{array}{@{}c@{\qquad}|@{\qquad}c@{}}\box0&\box2\end{array}\endgroup}
\definecolor{hlassign}{RGB}{255,236,179}
\definecolor{hlassume}{RGB}{200,235,205}
\definecolor{hlhavoc}{RGB}{225,210,245}
\newcommand{\HLbox}[3]{{\setlength{\fboxsep}{0pt}\colorbox{#1}{\(#2#3\)}}}
\newcommand{\HLassign}[1]{\mathpalette{\HLbox{hlassign}}{#1}}
\newcommand{\HLassume}[1]{\mathpalette{\HLbox{hlassume}}{#1}}
\newcommand{\HLhavoc}[1]{\mathpalette{\HLbox{hlhavoc}}{#1}}
\definecolor{hlsplit}{RGB}{200,222,250}

\newcommand{\ProgTriple}[3]{\begin{array}{@{}c@{\quad}|@{\quad}c@{\quad}|@{\quad}c@{}}#1&#2&#3\end{array}}
\newlength{\PTwP}\newlength{\PTwS}\newlength{\PTwD}
\newcommand{\SetColWidth}[4]{\settowidth{#1}{\(#2\)}%
  \settowidth{\dimen0}{\(#3\)}\ifdim\dimen0>#1 #1=\dimen0\fi
  \settowidth{\dimen0}{\(#4\)}\ifdim\dimen0>#1 #1=\dimen0\fi}
\newcommand{\ProgTripleAligned}[3]{\begin{array}{@{}l@{\quad}|@{\quad}l@{\quad}|@{\quad}l@{}}
  \makebox[\PTwP][l]{\(#1\)}&\makebox[\PTwS][l]{\(#2\)}&\makebox[\PTwD][l]{\(#3\)}\end{array}}
\newcommand{\AdSession}[1]{%
  \begin{array}[t]{@{}l@{}}
    \PV{T}:=\emptyset;\ \PV{tr}:=[\,];\\
    \kw{while}\ (\Const{next}_{#1}(|\PV{tr}|)\neq\Const{END})\ \{\\
    \quad \PV{q}:=\Const{next}_{#1}(|\PV{tr}|);\\
    \quad \kw{if}\ (\PV{q}\notin\Dom(\PV{T}))\ \{\\
    \qquad \Havoc{\PV{hash}};\\
    \qquad \PV{T}:=\PV{T}[\PV{q}\mapsto \PV{hash}]\\
    \quad\};\\
    \quad \Append{\PV{tr}}{(\PV{q},\PV{T}(\PV{q}))}\\
    \}
  \end{array}}
\newcommand{\AdServe}[1]{%
    \qquad \Append{\PV{tr}_{#1}}{(\PV{q}_{#1},\PV{F}(\Const{t}_{#1}\mathbin{\|}\PV{q}_{#1}))}\\}

\newcommand{\RefOn}[3]{#1\mathrel{\,\sqsubseteq_{#3}\,}#2}
\newsavebox{\RefineBox}\newsavebox{\BiRefineBox}\newlength{\RuleWd}
\newcommand{\ScaledRule}[1]{\ifdim\RuleWd>\linewidth
  \resizebox{\dimexpr\wd#1*\numexpr\linewidth\relax/\numexpr\RuleWd\relax\relax}{!}{\usebox{#1}}%
  \else\usebox{#1}\fi}
\definecolor{rhypernegred}{RGB}{190,30,30}
\newcommand{\RHyperAssertNeg}[1]{\textcolor{rhypernegred}{\mathpalette\RHHLtight{#1}}}
\newcommand{\ProgPairTight}[2]{\begin{array}{@{}l@{\quad}|@{\quad}l@{}}#1&#2\end{array}}
\newcommand{\SpecProg}{\begin{array}[t]{@{}l@{}}\HAt{\CName S}{}\\[0.2em]\Havoc{\PV{k}};\\\Assume{|\PV{k}|=|\PV{h}|};\\\PV{y}:=\PV{h}\oplus \PV{k}\end{array}}
\newcommand{\ReuseProgs}{\ProgPairTight{\begin{array}[t]{@{}l@{}}\HAt{\CName{I_R}}{}\\[0.2em]\Diff{\Havoc{\PV{b}};}\\\PV{i}:=0;\ \PV{k}:=[\,];\ \PV{y}:=[\,];\\\kw{while}\ (\PV{i}<|\PV{h}|)\ \{\\\quad \Append{\PV{y}}{\PV{h}[\PV{i}]\oplus \PV{b}};\\\quad \Append{\PV{k}}{\PV{b}};\ \PV{i}:=\PV{i}+1\\\}\end{array}}{\SpecProg}}
\newcommand{\OtpProgs}{\ProgPairTight{\begin{array}[t]{@{}l@{}}\HAt{\CName{I_F}}{}\\[0.2em]\PV{i}:=0;\ \PV{k}:=[\,];\ \PV{y}:=[\,];\\\kw{while}\ (\PV{i}<|\PV{h}|)\ \{\\\quad \Diff{\Havoc{\PV{b}};}\\\quad \Append{\PV{y}}{\PV{h}[\PV{i}]\oplus \PV{b}};\\\quad \Append{\PV{k}}{\PV{b}};\ \PV{i}:=\PV{i}+1\\\}\end{array}}{\SpecProg}}

\newsavebox{\RRbox}

\begin{document}

\title{Hyper Hoare Logic, Relationally}
\subtitle{Extended Version}

\author{Thibault Dardinier}
\orcid{0000-0003-2719-4856}
\affiliation{%
  \institution{New York University}
  \city{New York}
  \country{USA}}
\email{t.dardinier@nyu.edu}

\author{Matej Martin\v{c}ek}
\affiliation{%
  \department{Department of Computer Science}
  \institution{ETH Zurich}
  \city{Zurich}
  \country{Switzerland}}
\email{mmartincek@student.ethz.ch}

\author{Peter M\"uller}
\orcid{0000-0001-7001-2566}
\affiliation{%
  \department{Department of Computer Science}
  \institution{ETH Zurich}
  \city{Zurich}
  \country{Switzerland}}
\email{peter.mueller@inf.ethz.ch}

\begin{abstract}
  Many important program properties relate executions of several programs:
  for instance, an implementation refines a specification if each of its executions corresponds to some execution of the specification.
  Such \emph{relational properties} combine universal and existential quantification over executions in various ways.
  However, existing program logics either support arbitrary quantifier alternation, but only over executions of a single program,
  or relate several programs, but only for properties with a $\forall^*\exists^*$ quantifier prefix.
  Thus, no existing logic can express important relational properties,
  such as the violation of refinement ($\exists\forall$) or robust declassification of non-deterministic programs ($\exists^*\forall^*\exists^*$),
  or compose relational properties with different quantifier structures.

  This paper presents \logicLong{} (\logic{}), the first program logic for relational properties with arbitrary quantifier alternation over any number of programs.
  Its key idea is to track an indexed family of sets of reachable states, one set per program,
  and to let assertions quantify universally and existentially over the states of each set, in any order.
  Despite this expressiveness, reasoning in \logic{} is simple and compositional.
  Its rules apply to every quantifier structure, by treating universal and existential quantifiers dually:
  for instance, a novel rule runs the branches of a conditional as additional programs,
  so that a universal quantifier ranges over all branches, whereas an existential quantifier chooses one.
  Loops of any number of programs can be aligned depending on their current states,
  and properties with different quantifier structures can be combined, for instance to transfer properties along refinement.
  We use \logic{} to prove and to disprove relational properties with quantifier structures that no existing logic supports,
  such as $\exists\forall$, $\exists\forall\exists$, and $\forall\exists\forall$.
  We also prove that \logic{} is sound and relatively complete.
  All our results are mechanized in Lean.
\end{abstract}

\maketitle

\section{Introduction}
\label{sec:introduction}

Many important program properties are
defined relative to one or several other programs.
For example, an implementation $P$ \emph{refines} another program $S$, which acts as a specification, iff every execution of $P$ corresponds to some execution of $S$ \cite{abadiExistenceRefinementMappings1991}.
Properties that relate executions of multiple programs are called \emph{relational properties}~\cite{francezProductPropertiesTheir1983}.
They arise in many domains, such as
compilation correctness~\cite{bentonSimpleRelationalCorrectness2004,leroyFormalVerificationRealistic2009},
specification and refinement~\cite{abadiExistenceRefinementMappings1991,herlihyLinearizabilityCorrectnessCondition1990},
software evolution and testing~\cite{lahiriSYMDIFFLanguageAgnosticSemantic2012,fellnerMutationTestingHyperproperties2021},
numerical computing~\cite{hammelNumericalOrbitsChaotic1987,carbinProvingAcceptabilityProperties2012},
security~\cite{zdancewicRobustDeclassification2001,patrignaniFormalApproachesSecure2019},
or planning under uncertainty~\cite{liebchenConceptRecoverableRobustness2009,ben-talAdjustableRobustSolutions2004}.

Refinement is a $\forall\exists$ property:
it quantifies universally over the executions of $P$, and existentially over the executions of $S$. Other relational properties use different combinations of quantifiers.
For example, in the context of numerical computing,
relational properties are used to express that a simulation, which computes with rounding errors, correctly approximates the dynamical system it simulates:
every possible execution of the program performing the simulation stays close to some execution of a program that exactly describes the system ($\forall\exists$),
a property known as \emph{shadowing}~\cite{hammelNumericalOrbitsChaotic1987}.
Shadowing is \emph{unique}~\cite{goodExpansivityUniqueShadowing2020} iff every other exact execution that stays close to the simulation is also close to this one ($\forall\exists\forall$),
which guarantees that the simulation determines a single exact execution.

Relational properties are especially crucial to express security properties.
Many information-flow properties are based on indistinguishability:
for non-deterministic programs, two initial states that differ only in their secret inputs are \emph{indistinguishable} iff every execution from one state has the same observable behavior as some execution from the other, and vice versa ($\forall \exists$).
\emph{Robust declassification}~\cite{zdancewicRobustDeclassification2001}
allows a program to declassify some secret information,
but ensures that an active attacker cannot influence which information is declassified:
for any two attacks $a$ and $a'$,\footnote{Attacks are code that the attacker inserts into the program~\cite{myersEnforcingRobustDeclassification2006}, so the programs under $a$ and $a'$ differ.} two initial states indistinguishable under attack $a$ remain indistinguishable under attack $a'$,
which is an implication between two $\forall\exists$ properties (\ie $\exists^* \forall^* \exists^*$ in prenex form).

\subsection{State of the Art}

Despite their importance, relational properties remain hard to verify: existing program logics are fundamentally limited in the properties they can prove
and in how they can compose properties with different quantifier structures.

\paragraph{Expressivity}
Most relational program logics~\cite{bentonSimpleRelationalCorrectness2004,sousaCartesianHoareLogic2016,dosualdoProvingHypersafetyCompositionally2022,gladshteinMechanisedHypersafetyProofs2024a,gladshteinInfinitaryRelationalLogic2026}
support only $\forall^*$ properties, \ie they cannot express existential quantification over executions.
Logics that support existential quantification~\cite{dickersonRHLEModularDeductive2022,beutnerAutomatedSoftwareVerification2024,antonopoulosAlgebraAlignmentRelational2023a,nagasamudramAlignmentCompleteRelational2025a,wuEncodeRelational2025}
allow only a single quantifier alternation ($\forall^*\exists^*$).
In all these logics, pre- and postconditions are predicates over (possibly infinite) \emph{tuples} of states,
so the quantification scheme ($\forall^n$ or $\forall^n \exists^m$) is fixed.
In contrast, the pre- and postconditions of Hyper Hoare Logic (HHL)~\cite{dardinierHyperHoareLogic2024a} and Hyper Separation Logic~\cite{gospodinovHyperSeparationLogic2026a}
describe \emph{sets} of states,
which lets them express any quantifier alternation,
but only for \emph{hyperproperties}~\cite{clarksonHyperproperties2008}, \ie properties of several executions of \emph{one} program.
Thus, relational properties such as robust declassification ($\exists^* \forall^* \exists^*$), unique shadowing ($\forall \exists \forall$), or even violation of refinement ($\exists \forall$) cannot be proved in any existing program logic.

\paragraph{Compositionality}
Relational proofs often compose properties of different arities or quantifier structures.
For example, refinement ($\forall\exists$) preserves $\forall^*$ properties. Applying this property to conclude from the associativity ($\forall^4$) of a specification of a MapReduce operator that a refined implementation  is also associative requires combining $\forall\exists$ and $\forall^4$ properties.
Logics for $\forall^*$ properties~\cite{dosualdoProvingHypersafetyCompositionally2022,gladshteinMechanisedHypersafetyProofs2024a,gladshteinInfinitaryRelationalLogic2026} support combining different arities,
following the key idea of  Logic for Hyper-triples Composition (LHC)~\cite{dosualdoProvingHypersafetyCompositionally2022}: decoupling the arity of the specification from the number of programs in a triple,
whose assertions can thus describe programs that it does not run.
Yet they cannot express quantifier alternations, such as refinement.
Logics for $\forall^*\exists^*$ properties support different arities and some quantifier structures, but cannot compose them, as their quantification schemes are fixed.

\subsection{Approach}

In this paper, we present \emph{\logicLong{}} (\logic{}), a novel program logic for relational properties that addresses
these limitations.
\logic{} establishes triples of the form
\[
  \Triple{P}{\HProg{\HAt{i_1}{C_1}\HSep\cdots\HSep\HAt{i_n}{C_n}}}{Q}
\]
where $C_1,\dots,C_n$ are programs and $i_1,\dots,i_n$ are distinct indices that identify them (formally, a hyper-program is a partial map from indices to programs).
Crucially, pre- and postconditions of \logic{} triples are predicates over \emph{families of sets of states}:
$P$ constrains the sets of initial states of all programs together, and $Q$ the sets of final states they can reach.
For example, the triple
\[
  \Triple{\AllS{\phi}{\CName I}\ExS{\psi}{\CName S}\top}{\HProg{\HAt{\CName I}{\PV{x}:=1}\HSep\HAt{\CName S}{\Havoc{\PV{x}}}}}{\AllS{\phi}{\CName I}\ExS{\psi}{\CName S}\SV{\phi}{\PV{x}}=\SV{\psi}{\PV{x}}}
\]
expresses that the concrete assignment $\PV{x}:=1$ (at index $\CName I$) refines the non-deterministic assignment $\Havoc{\PV{x}}$ (at index $\CName S$).
Its postcondition expresses that for every final state
$\phi$ of the program $\CName I$, there exists a reachable final state $\psi$ for the specification $\CName S$ with the same value for $\PV{x}$. For this postcondition to hold, there must be at least one reachable initial state for $\CName S$ whenever $\CName I$ has a reachable initial state. This example shows how \logic{} triples allow one to quantify flexibly over states and relate the states of different executions (here, of different programs). In more realistic refinement proofs, these relations express coupling invariants.

Since the quantifiers are part of the assertions, they can be nested in any order:
swapping them in our example expresses that, conversely, $\CName S$ does \emph{not} refine $\CName I$,
as some final state $\psi$ of $\CName S$ differs in $\PV{x}$ from every final state of $\CName I$:
\[
  \Triple{\ExS{\psi}{\CName S}\top}{\HProg{\HAt{\CName I}{\PV{x}:=1}\HSep\HAt{\CName S}{\Havoc{\PV{x}}}}}{\ExS{\psi}{\CName S}\AllS{\phi}{\CName I}\SV{\psi}{\PV{x}}\neq\SV{\phi}{\PV{x}}}
\]

\logic{} advances existing reasoning principles and introduces several new ones. Its pre- and postconditions constrain \emph{sets of states} (as in Hyper Hoare Logic), which are \emph{indexed} (similar to the Logic for Hyper-triples Composition). \logic{} unifies and generalizes these reasoning principles
to relational properties with arbitrary quantifier alternation.
As a novel reasoning principle, \logic{} reasons about conditionals by running their branches as additional programs of the same triple, which moves the case analysis into the assertions:
a universal quantifier ranges over \emph{all} branches, whereas an existential quantifier \emph{chooses} one.
This makes \logic{} more powerful than Hyper Hoare Logic even for hyperproperties:
unlike Hyper Hoare Logic, \logic{} is relatively complete for syntactic assertions.
\logic{} also provides novel compositional rules,
such as rules that transfer properties along refinement, which no existing logic supports.
Finally, \logic{} introduces a novel \emph{alignment interface} for loops,
in which the proof chooses at each step which loops advance, and by how many iterations, depending on the current states of all programs;
it supports state-dependent alignments for any number of programs, including existentially quantified ones.

\subsection{Contributions}

We make the following contributions:
\begingroup\settowidth{\leftmargini}{\textbullet}\addtolength{\leftmargini}{\labelsep}%
\begin{itemize}
  \item We present \logic{}, a program logic for relational properties over any number of programs, whose assertion syntax allows arbitrary quantifier alternation.
  \item We present rules for loop-free programs, including a novel rule for conditionals, with which weakest preconditions of loop-free programs can be derived mechanically.
  \item We present loop rules that handle arbitrary quantifier alternation, even for unsynchronized executions, built on a novel alignment interface that supports state-dependent alignments.
  \item We present rules for modular reasoning, for example to combine triples with different quantifier structures, or to transfer relational properties along refinement and equivalence.
  \item We demonstrate \logic{} on case studies, including robust declassification ($\exists^*\forall^*\exists^*$), unique shadowing ($\forall\exists\forall$), recoverable robustness ($\exists\forall\exists$), and refutation of refinement ($\exists\forall$).
  \item We prove \logic{} sound and relatively complete, and mechanize all our results in Lean~\cite{mouraLean4Theorem2021}.
\end{itemize}\endgroup

\paragraph{Outline}
\secref{sec:overview} gives a high-level overview of \logic{} and its reasoning principles through examples,
while \secref{sec:logic} presents the logic and its metatheory formally,
and \secref{sec:case-studies} shows our case studies.
Finally, \secref{sec:related-work} discusses related work.
\section{Overview}
\label{sec:overview}

This section illustrates the main reasoning principles of \logic{} on examples:
triples and assertions (\secref{sec:overview:triples}), the rules for straight-line code (\secref{sec:overview:straightline}), branching (\secref{sec:overview:conditionals}), loops (\secref{sec:overview:loops}), and modular reasoning (\secref{sec:overview:compositionality}).

\subsection{Relational Hyper-Triples}
\label{sec:overview:triples}

\logic{} establishes triples of the form
$\TAssert{P}\ \mathbf C\ \TAssert{Q}$,
where the \emph{hyper-program} $\mathbf C:\iota\rightharpoonup\Stmt$
is a \emph{partial} map from indices to programs, and we call the program $\mathbf C(i)$ \emph{component}~$i$,
while the pre- and postconditions $P$ and $Q$ are interpreted as predicates $(\iota\to\mathcal P(\State))\to\mathbb B$ over \emph{total} maps from indices to sets of states.
Such a triple is valid iff, for every map $\mathbf S$ that satisfies $P$, the map $\mathbf S'$ satisfies $Q$,
where $\mathbf S'(i)$ is the set of final states reachable by executing $\mathbf C(i)$ from the states in $\mathbf S(i)$,
and $\mathbf S'(i)=\mathbf S(i)$ for the indices $i$ outside the domain of $\mathbf C$ (as if $\mathbf C(i)$ were skip).

The set $\Stmt$ of programs is defined by the following syntax:
\[
  C ::= \PV{x}:=e \mid C;C \mid C+C \mid \Skip
    \mid \Havoc{\PV{x}} \mid \Assume{b} \mid \While{b}{C}
\]
where $e$ ranges over expressions, $b$ over Boolean expressions, and $\PV{x}$ over program variables.\footnote{Program variables and expressions are typed, with arbitrary types such as numbers, lists or functions. An expression may apply arbitrary functions to the variables it reads. An assignment $\PV{x}:=e$ requires $e$ to have the type of $\PV{x}$, and $\Havoc{\PV{x}}$ assigns an arbitrary value of that type. We leave types implicit in this section; \secref{sec:logic:language} makes them explicit.}
Non-determinism comes in two forms:
$C_1+C_2$ executes either $C_1$ or $C_2$, and $\Havoc{\PV{x}}$ assigns an arbitrary value to $\PV{x}$.
The statement $\Assume{b}$ keeps only the executions in which $b$ holds, and discards the others.
Combined with $+$, $\Assume{b}$ encodes deterministic conditionals
$\IfThenElse{b}{C_1}{C_2}$
as $(\Assume{b};C_1)+(\Assume{\neg b};C_2)$.

Pre- and postconditions are predicates over families of sets of states, following the syntax:
\[
  P ::= t \mid P\land P \mid P\lor P
    \mid \AllS{\phi}{i}P \mid \ExS{\phi}{i}P
    \mid \forall z.\,P \mid \exists z.\,P
\]
where $i\in\iota$ is an index, and $t$ ranges over Boolean terms (which can reference bound states $\phi$ and bound variables $z$).
The state quantifiers $\AllS*{\phi}{i}$ and $\ExS*{\phi}{i}$ range over the states $\phi$ in the set at index $i$, and $\forall z$ and $\exists z$ over values.
Negation is defined inductively, by negating Boolean terms and dualizing connectives and quantifiers
(\eg $\neg(\AllS{\phi}{i}P)\triangleq\ExS{\phi}{i}\neg P$).
Implication is defined as $P\Rightarrow Q\triangleq\neg P\lor Q$.
Interactions with the sets of states are limited to these state quantifiers,
which are sufficient to express a wide range of relational properties, with any alternation of quantifiers over states.
This structure allows us to derive preconditions from postconditions by syntactic transformations (Sects.~\ref{sec:overview:straightline} and~\ref{sec:overview:conditionals}),
and to express necessary restrictions on the shape of assertions syntactically (Sects.~\ref{sec:overview:loops} and~\ref{sec:overview:compositionality}).

As a concrete example, the refinement triple from \secref{sec:introduction},
\[
  \Triple{\AllS{\phi}{\CName I}\ExS{\psi}{\CName S}\top}{\HProg{\HAt{\CName I}{\PV{x}:=1}\HSep\HAt{\CName S}{\Havoc{\PV{x}}}}}{\AllS{\phi}{\CName I}\ExS{\psi}{\CName S}\SV{\phi}{\PV{x}}=\SV{\psi}{\PV{x}}}
\]
uses indices $\iota\triangleq\{\CName I,\CName S\}$, and the hyper-program maps $\CName I$ to $\PV{x}:=1$ and $\CName S$ to $\Havoc{\PV{x}}$.
Its assertions thus describe \emph{pairs} $(S_{\CName I},S_{\CName S})$ of sets of states:
the precondition holds iff $\forall \phi\in S_{\CName I}.\,\exists \psi\in S_{\CName S}.\,\top$,
and the postcondition iff $\forall \phi\in S'_{\CName I}.\,\exists \psi\in S'_{\CName S}.\,\SV{\phi}{\PV{x}}=\SV{\psi}{\PV{x}}$,
for the sets $S'_{\CName I}$ and $S'_{\CName S}$ of final states.

Note that assertions may quantify over the states at indices that do not appear in the hyper-program.
For example, the refinement triple follows from the following two triples:
\[
\begin{gathered}
  \Triple{\AllS{\phi}{\CName I}\ExS{\psi}{\CName S}\top}{\HProg{\HAt{\CName S}{\Havoc{\PV{x}}}}}{\AllS{\phi}{\CName I}\ExS{\psi}{\CName S}\SV{\psi}{\PV{x}}=1}\\[0.3em]
  \Triple{\AllS{\phi}{\CName I}\ExS{\psi}{\CName S}\SV{\psi}{\PV{x}}=1}{\HProg{\HAt{\CName I}{\PV{x}:=1}}}{\AllS{\phi}{\CName I}\ExS{\psi}{\CName S}\SV{\phi}{\PV{x}}=\SV{\psi}{\PV{x}}}
\end{gathered}
\]
Each of these triples advances one program, and its assertions keep track of the relation to the other:
the first runs only $\CName S$, after which every state of $\CName I$ is matched by a final state of $\CName S$ with $\PV{x}=1$,
and the second runs only $\CName I$.
This ability to relate the states of programs not in the triple
is crucial for compositional reasoning,
to combine triples that relate different combinations of programs.

\begin{figure}[t]
\footnotesize
\[
\begin{gathered}
  \RHyperAssert{\left[
    (\ExS{\phi}{\CName1}\top)
    \land (\ExS{\phi}{\CName2}\top)
    \land (\ExS{\phi}{\CName3}\top)
    \land (\ExS{\phi}{\CName4}\top)
    \land (\AllS{\phi}{\CName1}\AllS{\psi}{\CName3}\SV{\phi}{\PV{s}}=\SV{\psi}{\PV{s}})
    \land (\AllS{\phi}{\CName2}\AllS{\psi}{\CName4}\SV{\phi}{\PV{s}}=\SV{\psi}{\PV{s}})
  \right]}
  \\[0.6em]
  \ProgPair{\begin{array}[t]{@{}l@{}}
    \HAt{\CName1,\CName2}{}\\[0.2em]
    \PV{log}:=[\PV{s}\bmod 2];\\
    \Havoc{\PV{c}};\ \Append{\PV{log}}{\PV{s}\oplus\PV{c}};\\
    \PV{resend}:=a(\PV{log});\\
    \kw{if}\ (\PV{resend})\ \{\\
    \quad \CodeComment{\Append{\PV{log}}{\PV{c}};}\\
    \quad \Havoc{\PV{c}};\ \Append{\PV{log}}{\PV{s}\oplus\PV{c}}\\
    \}
  \end{array}}{\begin{array}[t]{@{}l@{}}
    \HAt{\CName3,\CName4}{}\\[0.2em]
    \PV{log}:=[\PV{s}\bmod 2];\\
    \Havoc{\PV{c}};\ \Append{\PV{log}}{\PV{s}\oplus\PV{c}};\\
    \PV{resend}:=a'(\PV{log});\\
    \kw{if}\ (\PV{resend})\ \{\\
    \quad \CodeComment{\Append{\PV{log}}{\PV{c}};}\\
    \quad \Havoc{\PV{c}};\ \Append{\PV{log}}{\PV{s}\oplus\PV{c}}\\
    \}
  \end{array}}
  \\[0.6em]
  \RHyperAssert{\left[\mathsf{ind}(\CName1,\CName2)\Rightarrow\mathsf{ind}(\CName3,\CName4)\right]}
  \\[0.4em]
  \text{with }\mathsf{ind}(i,j)\triangleq\RHyperAssert{
    (\AllS{\phi}{i}\ExS{\psi}{j}\SV{\phi}{\PV{log}}=\SV{\psi}{\PV{log}})
    \land (\AllS{\psi}{j}\ExS{\phi}{i}\SV{\phi}{\PV{log}}=\SV{\psi}{\PV{log}})}
\end{gathered}
\]
\caption{Robust declassification~\cite{zdancewicRobustDeclassification2001}: if attack \(a\) (on the left) cannot distinguish two secrets from the public log, neither can attack \(a'\) (on the right).
The secret $\PV{s}$ and the pad $\PV{c}$ are natural numbers, and $\oplus$ is bitwise exclusive or.
We write $\Append{\PV{log}}{e}\triangleq\PV{log}:=\PV{log}\Concat[e]$, where $\Concat$ is list concatenation.
}
\label{fig:overview:declassification}
\end{figure}

\begin{example}[Robust declassification]
\label{ex:robust-declassification}
Let us now illustrate the expressiveness of \logic{} triples and the assertion language
with robust declassification~\cite{zdancewicRobustDeclassification2001}:
an active attacker, whose decisions affect the execution, cannot influence which information is declassified.

The program in \figref{fig:overview:declassification} performs one-time pad encryption. It maintains a secret number $\mathsf{s}$ and derives the ciphertext by masking it with a random number $\PV{c}$ (the pad). The ciphertext is sent out (modeled by appending it to a public log), along with the (declassified) parity of the secret. Under some conditions, the program masks the secret with a fresh pad and re-sends the ciphertext. We consider attackers that can influence the decision to re-send, based on the public log.

We express robust declassification as a relational hyper-triple with four components. In components $\CName1$ and $\CName2$, the decision to re-send is controlled by attacker $a$, whereas components $\CName3$ and $\CName4$ include attacker $a'$.
The predicate $\mathsf{ind}(i,j)$ expresses that components $i$ and $j$ cannot derive information about the secret from the public log because every log observed with one secret is also possible with another secret; so the executions of these components are indistinguishable.
Using this predicate,  the postcondition expresses that if attack $a$ cannot distinguish the secrets of components $\CName1$ and $\CName2$ then attack $a'$ cannot distinguish them either (by the second precondition, components $\CName3$ and $\CName4$ have the same secrets as components $\CName1$ and $\CName2$, respectively).

The first precondition requires the four initial sets of states to be nonempty. Without nonemptiness, the triple would not hold:
empty sets at $\CName1$ and $\CName2$ satisfy $\mathsf{ind}(\CName1,\CName2)$ vacuously, and leave the secrets at $\CName3$ and $\CName4$ unconstrained.

The triple holds because each message $\PV{s}\oplus\PV{c}$ can take any value whatever $\PV{s}$ is,
so the reachable logs depend on $\PV{s}$ only through its parity:
under any attack, two secrets are indistinguishable exactly when they have the same parity.
The attacker controls whether a second message is sent, but this message reveals nothing, since it is masked by a fresh $\PV{c}$.
If the commented-out statement were executed, \ie if a re-send also logged the old mask $\PV{c}$, an attack $a$ that never re-sends could still not distinguish the secrets, but an attack $a'$ that always re-sends would learn $\PV{s}$ (from $\PV{s} \oplus\PV{c}$ and $\PV{c}$).
\end{example}

As \exref{ex:robust-declassification} shows, \logic{} triples go beyond any fixed quantifier prefix:
since quantifiers are part of the assertions, they combine freely with logical connectives,
here to state an implication between two indistinguishability properties.
\subsection{Rules for Straight-Line Code}
\label{sec:overview:straightline}

Despite its expressive assertion language, \logic{} has simple rules for straight-line code,
which can be used to mechanically derive the weakest precondition of a hyper-program for a given postcondition by applying successive syntactic transformations.
Sequential composition and skip work as in Hoare logic.
The rules for deterministic assignments, non-deterministic assignments, and assumes all work in a similar way:
for a statement at index $i$, the precondition is obtained by recursively rewriting the postcondition
under each state quantifier over $i$, as follows
(where $\Subst{\_}{\_}{\_}$ denotes substitution, $\SV{\phi}{e}$ is the value of expression $e$ in state $\phi$, and $z$ is fresh):
\[
\begin{array}{@{}l@{\qquad}l@{\qquad}l@{\qquad}l@{}}
  & \PV{x}:=e & \Havoc{\PV{x}} & \Assume{b}\\[1mm]\hline
  \AllS{\phi}{i}F & \AllS{\phi}{i}\Subst{F}{\SV{\phi}{\PV{x}}}{\SV{\phi}{e}} & \AllS{\phi}{i}\forall z.\,\Subst{F}{\SV{\phi}{\PV{x}}}{z} & \AllS{\phi}{i}\SV{\phi}{b}\Rightarrow F\\[1mm]
  \ExS{\phi}{i}F & \ExS{\phi}{i}\Subst{F}{\SV{\phi}{\PV{x}}}{\SV{\phi}{e}} & \ExS{\phi}{i}\exists z.\,\Subst{F}{\SV{\phi}{\PV{x}}}{z} & \ExS{\phi}{i}\SV{\phi}{b}\land F
\end{array}
\]

The assignment rule replaces every read $\SV{\phi}{\PV{x}}$ of the assigned variable by the value $\SV{\phi}{e}$ of the assigned expression in the same state, as in Hoare logic.
The other two rules depend on the kind of quantifier.
The new value of a non-deterministic assignment ranges over all values under a universal quantifier,
whereas it can be chosen under an existential one.
Similarly, the guard of an assume becomes an assumption under a universal quantifier,
and an obligation under an existential one.
The rules apply to any nesting of quantifiers, and to several components at once.

\begin{figure}[t]
\footnotesize\renewcommand{\RHHLconn}{0.5mu}\renewcommand{\RHHLimp}{1mu}
\SetColWidth{\PTwP}{\HAt{\CName P}{\Havoc{\PV{t}}}}{\HAt{\CName P}{\Assume{30\le\PV{t}\le 37}}}{}%
\SetColWidth{\PTwS}{\HAt{\CName S}{\Havoc{\PV{d}_A,\PV{d}_B}}}{\HAt{\CName S}{\Assume{\PV{d}_A+\PV{d}_B\le 8}}}{\HAt{\CName S}{\PV{a}:=30+\PV{d}_A}}%
\SetColWidth{\PTwD}{\HAt{\CName D}{\Havoc{\PV{w}}}}{\HAt{\CName D}{\Assume{\PV{w}\le 7}}}{\HAt{\CName D}{\PV{dep}:=\PV{t}+\PV{w}}}%
\centering\scalebox{0.87}{\(
\begin{array}{@{}c@{}}
  \RHyperAssert{\left[(\ExS*{\pi}{\CName P}.\top)\land(\forall v.\ExS*{\delta}{\CName D}.\SV{\delta}{\PV{t}}=v)\right]}\\[0.3em]
  \models\ \RHyperAssert{\left[\ExS*{\pi}{\CName P}.\HLhavoc{\exists t^{\pi}}.30\le t^{\pi}\le 37\land(\AllS*{\sigma}{\CName S}.\HLhavoc{\forall d_A^{\sigma}}.\HLhavoc{\forall d_B^{\sigma}}.d_A^{\sigma}+d_B^{\sigma}\le 8\Rightarrow(\ExS*{\delta}{\CName D}.\HLhavoc{\exists w^{\delta}}.w^{\delta}\le 7\land\SV{\delta}{\PV{t}}=t^{\pi}\land 30+d_A^{\sigma}\le\SV{\delta}{\PV{t}}+w^{\delta}\land\SV{\delta}{\PV{t}}+w^{\delta}+20+d_B^{\sigma}\le 59))\right]}\\[0.3em]
  \ProgTripleAligned{\HAt{\CName P}{\Havoc{\PV{t}}}}{\HAt{\CName S}{\Havoc{\PV{d}_A,\PV{d}_B}}}{\HAt{\CName D}{\Havoc{\PV{w}}}}\\[0.3em]
  \RHyperAssert{\left[\ExS*{\pi}{\CName P}.\HLassume{\SV{\pi}{30\le\PV{t}\le 37}}\land(\AllS*{\sigma}{\CName S}.\HLassume{\SV{\sigma}{\PV{d}_A+\PV{d}_B\le 8}}\Rightarrow(\ExS*{\delta}{\CName D}.\HLassume{\SV{\delta}{\PV{w}\le 7}}\land\SV{\delta}{\PV{t}}=\SV{\pi}{\PV{t}}\land\SV{\sigma}{30+\PV{d}_A}\le\SV{\delta}{\PV{t}+\PV{w}}\land\SV{\delta}{\PV{t}+\PV{w}}+20+\SV{\sigma}{\PV{d}_B}\le 59))\right]}\\[0.3em]
  \ProgTripleAligned{\HAt{\CName P}{\Assume{30\le\PV{t}\le 37}}}{\HAt{\CName S}{\Assume{\PV{d}_A+\PV{d}_B\le 8}}}{\HAt{\CName D}{\Assume{\PV{w}\le 7}}}\\[0.3em]
  \RHyperAssert{\left[\ExS*{\pi}{\CName P}.\AllS*{\sigma}{\CName S}.\ExS*{\delta}{\CName D}.\SV{\delta}{\PV{t}}=\SV{\pi}{\PV{t}}\land\SV{\sigma}{\HLassign{30+\PV{d}_A}}\le\SV{\delta}{\HLassign{\PV{t}+\PV{w}}}\land\SV{\delta}{\HLassign{\PV{t}+\PV{w}}}+20+\SV{\sigma}{\PV{d}_B}\le 59\right]}\\[0.3em]
  \ProgTripleAligned{}{\HAt{\CName S}{\PV{a}:=30+\PV{d}_A}}{\HAt{\CName D}{\PV{dep}:=\PV{t}+\PV{w}}}\\[0.3em]
  \RHyperAssert{\left[\ExS*{\pi}{\CName P}.\AllS*{\sigma}{\CName S}.\ExS*{\delta}{\CName D}.\SV{\delta}{\PV{t}}=\SV{\pi}{\PV{t}}\land\SV{\sigma}{\HLassign{\PV{a}}}\le\SV{\delta}{\HLassign{\PV{dep}}}\land\SV{\delta}{\HLassign{\PV{dep}}}+20+\SV{\sigma}{\PV{d}_B}\le 59\right]}
\end{array}
\)}
\caption{Proof outline for recoverable robustness (\exref{ex:recoverable-robustness}), read bottom-up.
Each assertion is computed from the one below it by the rules of \secref{sec:overview:straightline},
except the first, the precondition of the triple, which entails the second ($\models$).
Highlights show what each rule rewrites (assignments in yellow, assumes in green, non-deterministic assignments in purple);
$t^{\pi}$, $d_A^{\sigma}$, $d_B^{\sigma}$ and $w^{\delta}$ are the values chosen for $\PV{t}$, $\PV{d}_A$, $\PV{d}_B$ and $\PV{w}$.
All variables range over \(\mathbb N\).}
\label{fig:overview:recoverable}
\end{figure}

\begin{example}[Recoverable robustness]
\label{ex:recoverable-robustness}
We illustrate these rules using the $\exists\forall\exists$ relational property \emph{recoverable robustness}~\cite{liebchenConceptRecoverableRobustness2009}, a concept from railway delay management~\cite{schobelIntegerProgrammingApproaches2007}:
a plan is recoverable if, in every delay scenario, some dispatching decision recovers from the delays.
We consider a scenario adapted from~\citet[p.~15]{liebchenConceptRecoverableRobustness2009}: passengers from a train A transfer to a train B and later to train C. Train A is scheduled to arrive at time 30, but might be delayed. The ride in train B takes 20 minutes, but might also be delayed. Passengers need to reach the arrival station of train B by time 59 to reach train C, which will leave on time. Transfers are instantaneous.
We would like to prove that, assuming that the cumulative delays of trains A and B are at most 8, there exists a schedule for train B that satisfies recoverable robustness.

\figref{fig:overview:recoverable} formalizes this proof in RHHL\@. Component $\CName P$ models the planner, which chooses the \emph{scheduled} departure time $\PV{t}$ for train~B to happen at most 7 minutes after the scheduled arrival of train~A. This upper bound is for the convenience of the passenger and not necessary to make the plan recoverable.
Component $\CName S$ models the actual delays of trains~A and~B, and stores the actual arrival time of train~A in variable $\PV{a}$.
Finally, component $\CName D$ models the dispatcher, which chooses the additional hold time for train~B and stores its \emph{actual} departure time in variable $\PV{dep}$.

The precondition requires the existence of an initial state for the planner as well as, for each scheduled departure time chosen by the planner, an initial state for the dispatcher with that departure time so that the dispatcher can follow any plan. The postcondition expresses recoverable robustness: there exists a plan, such that for each actual scenario, the dispatcher follows the plan ($\SV{\delta}{\PV{t}}=\SV{\pi}{\PV{t}}$) and passengers make both connections ($\SV{\sigma}{\PV{a}}\le\SV{\delta}{\PV{dep}}$ and $\SV{\delta}{\PV{dep}}+20+\SV{\sigma}{\PV{d}_B}\le 59$).

Each step of the outline applies one rule to several components at once.
The assumes turn the scenario's bound $\PV{d}_A+\PV{d}_B\le 8$ into an assumption,
and the bounds of the planner and the dispatcher into obligations;
the non-deterministic assignments quantify universally over the delays, since the plan must cope with every scenario,
and existentially over the planned departure and the hold, which the planner and the dispatcher choose.
Since the rules apply to arbitrary assertions, each choice happens at the right point: the planner must fix \(t^{\pi}\) before any delay is known, whereas the hold \(w^{\delta}\) may depend on the scenario, and only needs to make sense under the assumptions \(30\le t^{\pi}\le 37\) and \(d_A^{\sigma}+d_B^{\sigma}\le 8\).
Finally, the precondition entails the one we mechanically derived:
the planner chooses $t^{\pi}=31$, and in each scenario the dispatcher starts from a state with $\SV{\delta}{\PV{t}}=31$,
which the precondition provides, and holds B for $w^{\delta}=\max(0,d_A^{\sigma}-1)$.
Departing at 31 leaves a one-minute buffer after train~A's scheduled arrival, which, with the hold, absorbs any delay of A;
the buffer plus both delays fit in the 9-minute window before C departs.

\end{example}
\subsection{Branching}
\label{sec:overview:conditionals}

In straight-line code, all executions of a component run the same statements,
so the rules of \secref{sec:overview:straightline} rewrite the body of each state quantifier uniformly.
Branching breaks this uniformity: executions of the same component may take different branches,
and relating branching components requires reasoning about every combination of their branches.
The \logic{} rule for (non-deterministic) branching does so by running each branch as a separate component, with its own index:
\begin{mathpar}
\inferrule*[right=\RuleName{Choice}]{
  \Triple{P}{\BranchFam{J}{C}}{\Split{Q}}
}{
  \Triple{\Reindex{(j,s)\mapsto j}{P}}{\ChoiceFam{J}{C}}{Q}
}
\end{mathpar}

\noindent
Each component  $C_j^{\TagL}+C_j^{\TagR}$ in the conclusion of the rule
gives rise to two components $C_j^{\TagL}$ and $C_j^{\TagR}$ in the premise,
one for each branch.
The transformation $\SplitTrans$ turns the postcondition $Q$ into one that considers all combinations of the branches taken by the components:
\[
\begin{aligned}
  \Split{\AllS{\phi}{j}F} &\triangleq (\AllS{\phi}{(j,\TagL)}\Split{F})\land(\AllS{\phi}{(j,\TagR)}\Split{F})\\
  \Split{\ExS{\phi}{j}F} &\triangleq (\ExS{\phi}{(j,\TagL)}\Split{F})\lor(\ExS{\phi}{(j,\TagR)}\Split{F})
\end{aligned}
\]
In the universal case, we must account for all executions, which may take either branch, so both branches must establish the  postcondition $F$ (hence the conjunction).
In contrast, the existential case requires us to exhibit only one execution that establishes $F$, hence the disjunction is sufficient.

The precondition of the conclusion, $\Reindex{(j,s)\mapsto j}{P}$, is $P$ with each state quantifier $\AllS*{\phi}{(j,s)}$ or $\ExS*{\phi}{(j,s)}$ replaced by $\AllS*{\phi}{j}$ or $\ExS*{\phi}{j}$, respectively:
both branches and the overall choice-statement start from the same set of initial states.

Conditionals, encoded with $+$ and $\Assume{}$ (\secref{sec:overview:triples}), are
handled by \rname{Choice} and the rule for assume in each branch:
a universal quantifier ranges over \emph{all} branches, each under its guard (${\SV{\phi}{b}\Rightarrow\cdots}$),
whereas an existential one \emph{chooses} one branch, whose guard it must satisfy (${\SV{\phi}{b}\land\cdots}$).

\begin{figure}[t]
\footnotesize\renewcommand{\RHHLconn}{0.5mu}\renewcommand{\RHHLimp}{1mu}
\centering\scalebox{0.96}{\(
\begin{array}{@{}c@{}}
  \RHyperAssert{\left[\begin{array}{@{}r@{}l@{}l@{}l@{}l@{}}&(\ExS{\sigma}{(\CName N,\TagL)}&&(\AllS{\tau}{(\CName O,\TagL)}\SV{\tau}{b_1}\Rightarrow \SV{\sigma}{e_1}\le \SV{\tau}{e_1})&{}\land(\AllS{\tau}{(\CName O,\TagR)}\SV{\sigma}{e_1}\le \SV{\tau}{e_2}))\\\lor&(\ExS{\sigma}{(\CName N,\TagR)}&\SV{\sigma}{b_2}\land &(\AllS{\tau}{(\CName O,\TagL)}\SV{\tau}{b_1}\Rightarrow \SV{\sigma}{e_3}\le \SV{\tau}{e_1})&{}\land(\AllS{\tau}{(\CName O,\TagR)}\SV{\sigma}{e_3}\le \SV{\tau}{e_2}))\end{array}\right]}\\[0.3em]
  \begin{array}{@{}l@{\quad}|@{\quad}l@{\quad}|@{\quad}l@{\quad}|@{\quad}l@{}}
    \HAt{(\CName O,\TagL)}{\Assume{b_1};\ \PV{t}:=e_1} & \HAt{(\CName O,\TagR)}{\PV{t}:=e_2} & \HAt{(\CName N,\TagL)}{\PV{t}:=e_1} & \HAt{(\CName N,\TagR)}{\Assume{b_2};\ \PV{t}:=e_3}
  \end{array}\\[0.3em]
  \RHyperAssert{\left[\begin{array}{@{}r@{}l@{}l@{}l@{}l@{}}&(\ExS{\sigma}{(\CName N,\TagL)}&&(\AllS{\tau}{(\CName O,\TagL)}\SV{\sigma}{\PV{t}}\le \SV{\tau}{\PV{t}})&{}\land(\AllS{\tau}{(\CName O,\TagR)}\SV{\sigma}{\PV{t}}\le \SV{\tau}{\PV{t}}))\\\lor&(\ExS{\sigma}{(\CName N,\TagR)}&&(\AllS{\tau}{(\CName O,\TagL)}\SV{\sigma}{\PV{t}}\le \SV{\tau}{\PV{t}})&{}\land(\AllS{\tau}{(\CName O,\TagR)}\SV{\sigma}{\PV{t}}\le \SV{\tau}{\PV{t}}))\end{array}\right]}\\
  \noalign{\vskip 0.4em}\hline\noalign{\vskip 0.4em}
  \RHyperAssert{\left[\begin{array}{@{}r@{}l@{}l@{}l@{}l@{}}&(\ExS{\sigma}{\CName N}&&(\AllS{\tau}{\CName O}\SV{\tau}{b_1}\Rightarrow \SV{\sigma}{e_1}\le \SV{\tau}{e_1})&{}\land(\AllS{\tau}{\CName O}\SV{\sigma}{e_1}\le \SV{\tau}{e_2}))\\\lor&(\ExS{\sigma}{\CName N}&\SV{\sigma}{b_2}\land &(\AllS{\tau}{\CName O}\SV{\tau}{b_1}\Rightarrow \SV{\sigma}{e_3}\le \SV{\tau}{e_1})&{}\land(\AllS{\tau}{\CName O}\SV{\sigma}{e_3}\le \SV{\tau}{e_2}))\end{array}\right]}\\[0.3em]
  \ProgPair{\HAt{\CName O}{(\Assume{\underbrace{\PV{g}\le 50}_{b_1}};\ \PV{t}:=\underbrace{0.1\cdot\PV{g}}_{e_1})+(\PV{t}:=\underbrace{0.2\cdot(\PV{g}-10)}_{e_2})}}{\HAt{\CName N}{(\PV{t}:=\underbrace{0.1\cdot\PV{g}}_{e_1})+(\Assume{\underbrace{\PV{g}\le 40}_{b_2}};\ \PV{t}:=\underbrace{0.2\cdot(\PV{g}-30)}_{e_3})}}\\[0.3em]
  \RHyperAssert{\left[\ExS{\sigma}{\CName N}\AllS{\tau}{\CName O}\SV{\sigma}{\PV{t}}\le \SV{\tau}{\PV{t}}\right]}
\end{array}
\)}\par
\caption{A tax reform \(\CName N\), compared with the current law \(\CName O\), for a single taxpayer (\exref{ex:tax-reform}).
Bottom: the conclusion of \rname{Choice}. Top: its premise, with the precondition computed by the rules of \secref{sec:overview:straightline}.
The guards \(b_1\), \(b_2\) and the tax expressions \(e_1\), \(e_2\), \(e_3\) are named at the bottom.}
\label{fig:overview:ifsplit}
\end{figure}

\begin{example}[Tax reform]
\label{ex:tax-reform}
We illustrate \rname{Choice} on the $\exists\forall$ property of \figref{fig:overview:ifsplit},
which compares a current tax law $\CName O$ with a proposed reform $\CName N$.
Under the current law, a taxpayer with a gross income $\PV{g} \leq 50$ can choose between a flat rate of $10\%$
and a deduction of $10$ followed by a rate of $20\%$ on the rest; above $50$, only the latter option is available.
The reform opens the flat rate to all taxpayers, and triples the deduction to $30$,
but restricts it to taxpayers with a gross income of at most $40$.

The triple holds iff the reform is a \emph{Pareto improvement}: no taxpayer is worse off.
We start from the precondition $\RHyperAssert{(\AllS{\tau}{\CName O}\AllS{\sigma}{\CName N}\SV{\tau}{\PV{g}}=\SV{\sigma}{\PV{g}})\land(\ExS{\sigma}{\CName N}\top)}$,
which we will later connect with the triple in \figref{fig:overview:ifsplit} using the rule of consequence.
It considers one income at a time:%
\footnote{Alternatively, a single triple can consider all taxpayers at once, with the precondition $\top$ and the postcondition $\RHyperAssert{\AllS{\rho}{\CName N}\ExS{\sigma}{\CName N}\SV{\sigma}{\PV{g}}=\SV{\rho}{\PV{g}}\land(\AllS{\tau}{\CName O}\SV{\sigma}{\PV{g}}=\SV{\tau}{\PV{g}}\Rightarrow\SV{\sigma}{\PV{t}}\le\SV{\tau}{\PV{t}})}$.}
all filings have the same (arbitrary) income, and the reform allows at least one.
For this income, the postcondition $\RHyperAssert{\ExS{\sigma}{\CName N}\AllS{\tau}{\CName O}\SV{\sigma}{\PV{t}}\le\SV{\tau}{\PV{t}}}$
expresses that some way to file under the reform is at least as good as every way to file under the current law.

The precondition of the conclusion in \figref{fig:overview:ifsplit} is derived \emph{mechanically} from its postcondition:
$\SplitTrans$ gives the postcondition of the premise, the rules of \secref{sec:overview:straightline} compute its \emph{weakest} precondition (all four programs are straight-line), and $\ReindexTrans{(j,s)\mapsto j}$ gives the precondition of the conclusion.
Our precondition entails it by a case analysis on the common income $\PV{g}$:
if $\PV{g}\ge 20$, a flat filing satisfies the first disjunct;
otherwise, the guard $b_2$ holds, and a filing with the deduction satisfies the second.
\end{example}

\paragraph{Comparison with the state of the art.}
Existing relational logics handle conditionals by splitting the proof into one triple per combination of branches~\cite{dickersonRHLEModularDeductive2022,beutnerAutomatedSoftwareVerification2024,nagasamudramAlignmentCompleteRelational2025a}. This splitting does not extend to our setting: for instance, splitting the postcondition \(\ExS{\sigma}{\CName N}\AllS{\tau}{\CName O}\SV{\sigma}{\PV{t}}\le\SV{\tau}{\PV{t}}\) of \exref{ex:tax-reform} into one triple per branch would let each triple choose its own witness \(\sigma\), whereas the property requires the \emph{same} \(\sigma\) for both branches. Also, it is unclear how to split an assertion whose state quantifiers occur under connectives, such as the guarded and conjoined quantifiers of robust declassification (\exref{ex:robust-declassification}). In contrast, with \rname{Choice}, the case analysis takes place within a single triple: each branch is a separate component, so a single assertion relates all branches at once.

Moreover, with \rname{Choice} and the rules of \secref{sec:overview:straightline}, \logic{} is \emph{complete} for loop-free hyper-programs:
as illustrated by \exref{ex:tax-reform}, the weakest precondition of every loop-free hyper-program, for any postcondition, can be derived mechanically.
Yet even for $\forall^*\exists^*$ properties,
the splitting into separate triples performed by existing logics is incomplete for non-deterministic choice, as noted by \citet{nagasamudramAlignmentCompleteRelational2025a}:
an existential execution must succeed in every branch whose guard holds, instead of one chosen branch,
which is incomplete when guards are not mutually exclusive.
\subsection{Loops}
\label{sec:overview:loops}

Relational reasoning about loops faces two important challenges.
First, different quantifier structures require different reasoning principles.
For example, proving a postcondition of the shape $\exists^+ \forall^*$ requires termination measures to prove that the existentially quantified executions terminate (such that a final state exists),
whereas for $\forall^+ \exists^*$ postconditions, it is sufficient to prove that they exit whenever the universally quantified executions do.
To address this challenge, \logic{} provides two primitive loop rules (\secref{sec:logic:loops}): \rname{WhileForall}, for properties that start with a universal state quantifier, and \rname{WhileExists}, for properties that start with an existential one, which requires proving termination. Each rule handles the outermost state quantifier of the postcondition, so the two rules can be combined to prove properties with any quantifier alternation, without requiring the executions to be synchronized. From them, we derive simpler rules for common cases (\appref{app:derived-loop-rules}):
\rname{WhileSync}, for \emph{synchronized} executions (\ie{} all executions exit the loop at the same time) and properties that start with $\forall^+$,
and \rname{WhileForallExists}, for $\forall^+\exists^*$ properties of loops that are potentially not synchronized\footnote{\rname{WhileForallExists} is also sound for postconditions that start with $\exists^+$, but is of little use for them: its exit premise then requires an existentially quantified execution that has already exited after any number of alignment steps, including zero.}.
For example, \rname{WhileExists} can be combined with \rname{WhileForallExists} to prove a property of the shape $\exists^+ \forall^* \exists^*$.

Second, a proof must choose how to \emph{align} the executions:
relational proofs are much simpler when they reason about corresponding iterations of the loops \emph{together},
so that the invariant relates the states of the executions at these points (for instance, after every iteration), instead of only after the loops have terminated, which typically requires proving more complex properties~\cite{eilersModularProductPrograms2019a}.
Which iterations correspond often depends on the current states:
for instance, to prove that a function computes the same result on a run-length encoded list (e.g., $[(3,\mathtt{a}),(1,\mathtt{b})]$ for $[\mathtt{a},\mathtt{a},\mathtt{a},\mathtt{b}]$) as on the decoded list, one iteration over a run of $k$ equal elements corresponds to $k$ iterations over the decoded list.
To address this challenge, the loop rules of \logic{} share a novel alignment interface
with which a proof chooses, depending on the current states, which components advance at each step, and by how many iterations.
We illustrate this interface on the rule \rname{WhileForallExists}:%
\footnote{We show a simplified version of the rule. The full rule (\figref{fig:derived-loop-rules}, \appref{app:derived-loop-rules}) also lets the postcondition $Q$ depend on the index $n$, and additionally concludes that all guards are false after the loop.}
\begin{mathpar}
\inferrule*[right=\RuleName{WhileForallExists}]{
  \Admissible{J}{I_n}{A_m}
  \\
  \forall n,m.\;\Triple{I_n\land A_m}{\Fam{J}{\bigl(\IfThen{\Cpt b}{\Cpt C}\bigr)^{m(\FamVar)}}}{I_{n+1}}
  \\\\
  \forall n.\;\Triple{I_n}{\HAssume{J}{\neg\Cpt b}}{Q}
  \\
  \NoFAEOn{J}{Q}
}{
  \Triple{I_0}{\HWhile{J}{\Cpt b}{\Cpt C}}{Q}
}
\end{mathpar}

Let us unpack this rule.
An \emph{alignment step} $m$ runs $m(j)$ iterations of each component $j\in J$, possibly $0$ (component $j$ then does not advance), with at least one component advancing. The above rule requires a loop invariant $I_n$, which must hold before the loop (for $n=0$) and after each alignment step, so that $n$ counts the alignment steps taken so far.
The second premise requires every alignment step to preserve the invariant.
The rule uses the \emph{guarded} loop body $\IfThen{\Cpt b}{\Cpt C}$ rather than $\Cpt C$ itself,
so that the proof does not have to track when each execution exits: a guarded iteration does nothing in an execution that has already exited the loop.
Executions may thus exit after different numbers of alignment steps,
and the third premise requires those that have exited after $n$ steps
(that is, for which $\neg b_j$ holds), to satisfy $Q$.
Collecting the final states over all alignment steps in this way is sound when no universal quantifier over a component in $J$ occurs under an existential one (fourth premise):
the witness of an existential quantifier keeps its final state once it has exited,
whereas a universal quantifier under it would also range over states that exit later.

Besides alignment steps, the alignment interface uses an
\emph{alignment condition} $A_m$ to specify when the alignment step $m$ is \emph{active}, \ie{} in which sets of states the second premise must hold.
Since $A_m$ is an assertion, which step is taken can depend on the states of the related executions:
a constant $A$ gives a fixed alignment, such as the lockstep alignment ($\top$ if $m(j)=1$ for all $j\in J$, and $\bot$ otherwise),
whereas an $A$ that reads the states (as in the example below) gives a state-dependent alignment.
The first premise requires $A$ to be \emph{admissible} (\defref{def:admissible}), which is necessary for the rule to be sound:
\emph{non-blocking}, so that at least one alignment step is active at any point (otherwise, the proof could get stuck before the loops exit), and \emph{fair}, so that every component is eventually allowed to advance (otherwise, the proof could ignore a component forever, and miss its exits).

\begin{figure}[t]
\footnotesize
\[
\begin{gathered}
  \RHyperAssert{\left[\AllS{p_0}{\CName0}\AllS{p_1}{\CName1}\ExS{\rho}{\CName R}\top\right]}\\[0.4em]
  \begin{array}{@{}l@{\enspace}|@{\enspace}l@{\enspace}|@{\enspace}l@{}}
    \HAt{\CName0}{} & \HAt{\CName1}{} & \HAt{\CName R}{}\\[0.2em]
    \AdSession{0} & \AdSession{1} &
    \begin{array}[t]{@{}l@{}}
      \Havoc{\PV{F}};\ \PV{tr}_0,\PV{tr}_1:=[\,];\\
      \kw{while}\ (\Const{next}_0(|\PV{tr}_0|)\neq\Const{END}\lor\Const{next}_1(|\PV{tr}_1|)\neq\Const{END})\ \{\\
      \quad \PV{q}_0:=\Const{next}_0(|\PV{tr}_0|);\ \PV{q}_1:=\Const{next}_1(|\PV{tr}_1|);\\
      \quad \kw{if}\ (\Const{prio}(\PV{q}_0,\PV{q}_1)>0)\ \{\\
      \AdServe{0}
      \quad\}\ \kw{else}\ \{\\
      \AdServe{1}
      \quad\}\\
      \}
    \end{array}
  \end{array}\\[0.4em]
  \RHyperAssert{\left[\AllS{p_0}{\CName0}\AllS{p_1}{\CName1}\ExS{\rho}{\CName R}
    \SV{\rho}{\PV{tr}_0}=\SV{p_0}{\PV{tr}}\land\SV{\rho}{\PV{tr}_1}=\SV{p_1}{\PV{tr}}\right]}
\end{gathered}
\]
\caption{Domain separation over a shared random function (\exref{ex:domain-separation}):
two sessions with their own random functions (\(\CName0\), \(\CName1\)) and, alternatively, one server that computes all hashes from a single function (\(\CName R\)).
Queries, tags, and answers are bit strings, the tags \(\Const{t}_0\) and \(\Const{t}_1\) are constants, and \(\mathbin{\|}\) is concatenation;
the policy \(\Const{prio}\) prefers any query over \(\Const{END}\).
}
\label{fig:overview:loops}
\end{figure}

\begin{example}[Domain separation]
\label{ex:domain-separation}
We illustrate the rule \rname{WhileForallExists} and its alignment interface on \emph{domain separation}~\cite{bellareSeparateYourDomains2020}, a $\forall\forall\exists$ property.
Many systems use several independent hash functions, for instance, one per cryptographic scheme.
Domain separation implements all of them with a single hash function $\PV{F}$: client $k$ prefixes each input with its own tag $\Const{t}_k$, and evaluates $\PV{F}(\Const{t}_k\mathbin{\|}x)$.
Insufficient domain separation, that is, situations where different clients produce the \emph{same} input to $\PV{F}$ and thus can obtain hash values of other clients,
enabled attacks on three first-round submissions to the NIST post-quantum cryptography standardization~\cite{bellareSeparateYourDomains2020}.

We can express and prove domain separation in RHHL by showing that each behavior of two individual hash functions can also be produced by an alternative implementation using a single hash function with tagging. Components $\CName0$ and $\CName1$ in \figref{fig:overview:loops} are the implementations of two \emph{sessions} that each take a sequence of queries from their respective clients (modeled by the function $\mathsf{next}_k$) and append to their output transcript $\PV{tr}$ a tuple consisting of the query $\PV{q}$ and its hash.
As is common in security proofs, we model hash functions as random functions. The two sessions define their hash functions lazily: all hash values computed so far are stored in a table $\PV{T}$. A special $\Const{END}$ query, at position $N_k$, terminates the session.

Component $\CName R$ is an alternative implementation as a monolithic \emph{server} using domain separation. It draws a single random function $\PV{F}$ upfront, and serves one query per iteration, chosen by a policy $\Const{prio}$.
We assume that the tags $\Const{t}_0\neq\Const{t}_1$ have the same length, for example $\Const{t}_0 = 0$ and $\Const{t}_1 = 1$.
The postcondition states that sharing $\PV{F}$ preserves every behavior of separate hash functions: every pair of session transcripts is reproduced by some run $\rho$ of the server.

Intuitively, the triple holds because the tags send queries of different sessions to different inputs of $\PV{F}$, so the server can reproduce any hash values that the sessions produce.
Proving it raises two challenges.
First, the proof must align the server's loop with the loops of sessions, although which session the server advances depends on the pending queries.
We apply \rname{WhileForallExists} to the three loops, with an alignment that follows the server's own policy: each step runs one iteration of $\CName R$ with one iteration of the session it serves;
writing a step as $(m(\CName0),m(\CName1),m(\CName R))$, and $q_k$ for the pending query $\Const{next}_k(|\SV{p_k}{\PV{tr}}|)$ of session $k$:
\[
  \begin{alignedat}{2}
  A_{(1,0,1)}&{}\triangleq\RHyperAssert{\AllS{p_0}{\CName0}\AllS{p_1}{\CName1}\Const{prio}(q_0,q_1)>0}
  &\qquad A_{(1,1,1)}&{}\triangleq\RHyperAssert{\AllS{p_0}{\CName0}\AllS{p_1}{\CName1}q_0=q_1=\Const{END}}\\
  A_{(0,1,1)}&{}\triangleq\RHyperAssert{\AllS{p_0}{\CName0}\AllS{p_1}{\CName1}\Const{prio}(q_0,q_1)\le0}
  &\qquad A_m&{}\triangleq\bot\text{ otherwise}
  \end{alignedat}
\]
These conditions are admissible: the server always prefers one of the two pending queries, so one of them always holds (non-blocking),
and since each session has finitely many queries, every component eventually advances (fair).

The second challenge is that the server draws $\PV{F}$ upfront, whereas the sessions sample their hash functions lazily:
the run of the server that reproduces the sessions must draw the right function $\PV{F}$, which depends on hash values that the sessions give only later.
To address this challenge, we leverage the fact that assertions in \logic{} can mix quantifiers over values (here, the possible choices for $\PV{F}$) and over states, with the following invariant $I_n$.
\begin{align*}
  &\RHyperAssert{\AllS{p_0}{\CName0}\AllS{p_1}{\CName1}\bigl(|\SV{p_0}{\PV{tr}}|+|\SV{p_1}{\PV{tr}}|=\min(n,N_0+N_1)\land|\SV{p_0}{\PV{tr}}|\le N_0\land|\SV{p_1}{\PV{tr}}|\le N_1}\tag{lengths}\label{eq:inv-lengths}\\
  &\quad\RHyperAssert{{}\land\forall f.\,\bigl((\forall q\in\Dom(\SV{p_0}{\PV{T}}).\,f(\Const{t}_0\mathbin{\|}q)=\SV{p_0}{\PV{T}}(q))\land(\forall q\in\Dom(\SV{p_1}{\PV{T}}).\,f(\Const{t}_1\mathbin{\|}q)=\SV{p_1}{\PV{T}}(q))}\notag\\
  &\quad\RHyperAssert{\phantom{{}\land\forall f.\,}\Rightarrow\ExS{\rho}{\CName R}\SV{\rho}{\PV{F}}=f\land
      \SV{\rho}{\PV{tr}_0}=\SV{p_0}{\PV{tr}}\land\SV{\rho}{\PV{tr}_1}=\SV{p_1}{\PV{tr}}\bigr)\bigr)}\tag{prophecy}\label{eq:inv-prophecy}
\end{align*}
Conjunct~\eqref{eq:inv-prophecy} constructs the witness for $\PV{F}$ step by step:
it keeps alive every candidate value $f$ for $\PV{F}$ consistent with the answers seen so far, and each new answer prunes those that disagree with it.
Since neither tag is a prefix of the other, some candidate always remains.
Conjunct~\eqref{eq:inv-lengths} links the alignment step $n$ to the lengths of the transcripts, to prove the alignment admissible.

To our knowledge, no other relational logic supports this proof, which aligns the loops along the server's policy and builds the server's run step by step.
Logics for $\forall\exists$ properties of two programs~\cite{wuEncodeRelational2025,nagasamudramAlignmentCompleteRelational2025a} cannot express it,
and logics for more programs align loops only in lockstep or with fixed iteration counts~\cite{dickersonRHLEModularDeductive2022,beutnerAutomatedSoftwareVerification2024}.
Moreover, these logics construct the existentially quantified execution eagerly: a proof would have to choose the server's \(\PV{F}\) when \(\CName R\) draws it, before the sessions sample any hash value, and no single choice matches every hash value they may sample. These logics would thus need to be extended with prophecy variables~\cite{abadiExistenceRefinementMappings1991,beutnerProphecyVariablesHyperproperty2022}. \logic{} needs none: conjunct~\eqref{eq:inv-prophecy} defers the choice of \(\PV{F}\) until after the loops, since an existential state quantifier only requires a suitable run of \(\CName R\) to exist among the current states.
\end{example}

\paragraph{Disproving domain separation.}
Without the assumption on the tags, for instance if one is a prefix of the other ($\Const{t}_0=0$ and $\Const{t}_1=00$), two queries of different sessions can collide:
$\Const{t}_0\mathbin{\|}\Const{next}_0(i)=\Const{t}_1\mathbin{\|}\Const{next}_1(j)$ for some $i<N_0$ and $j<N_1$ (\eg $\Const{t}_0\mathbin{\|}01=\Const{t}_1\mathbin{\|}1$).
We can then prove that domain separation is violated, with the $\exists\exists\forall$ negation of the postcondition ($\mathbf C$ is the hyper-program of \figref{fig:overview:loops}):
\[
  \Triple{\ExS{p_0}{\CName0}\ExS{p_1}{\CName1}\top}{\mathbf C}{\ExS{p_0}{\CName0}\ExS{p_1}{\CName1}\AllS{\rho}{\CName R}\SV{\rho}{\PV{tr}_0}\neq\SV{p_0}{\PV{tr}}\lor\SV{\rho}{\PV{tr}_1}\neq\SV{p_1}{\PV{tr}}}
\]
This proof combines \rname{WhileExists} on each session, which chooses different answers to the two colliding queries,
with \rname{WhileForallExists} on the server alone, whose invariant states that every logged answer is $\PV{F}$'s.
It thus aligns the loops differently: the choice of alignment depends on what we want to prove.
\subsection{Modularity}
\label{sec:overview:compositionality}

So far, we have presented rules to prove triples by reasoning about the code of the programs they relate.
Modular reasoning instead reuses specifications: once a triple is proved, it can be used to derive new triples without reasoning about the code again.
We show two ways in which \logic{} supports such reuse: composing triples, and transferring properties along refinement.

\paragraph{Composing triples.}
Existing logics for \(\forall^*\exists^*\) properties~\cite{dickersonRHLEModularDeductive2022,beutnerAutomatedSoftwareVerification2024,antonopoulosAlgebraAlignmentRelational2023a,nagasamudramAlignmentCompleteRelational2025a,wuEncodeRelational2025} fix the quantification schemes of their triples:
a triple relates \(n+m\) programs, and states that for all executions of the first \(n\) programs, there exist executions of the last \(m\) such that the postcondition holds (a \(\forall^n\exists^m\) property).
In \logic{}, the quantifiers live in the assertions instead, and can range over the states of programs that do not appear in the triple (\secref{sec:overview:triples}).
Triples thus compose in three ways that a fixed scheme rules out:
(1)~Triples with different quantifier structures can be combined, since combining them is ordinary logical reasoning on their assertions;
(2)~Triples about overlapping sets of programs can be combined;
(3)~A program whose states the postcondition does not mention can be removed from a triple, so that a proof can use \emph{auxiliary} programs, which appear in intermediate triples but not in the conclusion.

The following example illustrates all three (where
 \(\RHyperAssert{\RefOn{i}{j}{X}}\triangleq\RHyperAssert{\AllS{\phi}{i}\ExS{\psi}{j}\phi\AgreeOn{X}\psi}\)
 expresses that component \(i\) refines component \(j\) on the variables \(X\)):
\[
\inferrule*{
\inferrule*{
  \Triple{\RefOn{\CName O}{\CName B}{X}}{\HProg{\HAt{\CName O}{C_O}\HSep\HAt{\CName B}{C_B}}}{\RefOn{\CName O}{\CName B}{Y}}
  \\
  \Triple{\ExS{\nu}{\CName N}P(\nu)}{\HProg{\HAt{\CName N}{C_N}\HSep\HAt{\CName B}{C_B}}}{\neg(\RefOn{\CName N}{\CName B}{Y})}
}{
  \Triple{(\ExS{\nu}{\CName N}P(\nu))\land\RefOn{\CName O}{\CName B}{X}}{\HProg{\HAt{\CName N}{C_N}\HSep\HAt{\CName O}{C_O}\HSep\HAt{\CName B}{C_B}}}{\neg(\RefOn{\CName N}{\CName B}{Y})\land\RefOn{\CName O}{\CName B}{Y}}
}
}{
  \Triple{\ExS{\nu}{\CName N}P(\nu)}{\HProg{\HAt{\CName N}{C_N}\HSep\HAt{\CName O}{C_O}}}{\neg(\RefOn{\CName N}{\CName O}{Y})}
}
\]
This derivation shows that if a program \(C_O\) (the old implementation) refines (with inputs \(X\) and outputs \(Y\)) a program \(C_B\) (the specification), but another program \(C_N\) (the new implementation) does \emph{not} refine \(C_B\) on some input that satisfies \(P\), then \(C_N\) does not refine \(C_O\) either.
The right premise can come from a test in which \(C_N\) produces an output that the specification excludes (\eg{} a negative output, if \(C_B\) produces only non-negative ones);
the conclusion then exhibits a \emph{regression}, an output of \(C_N\) that \(C_O\) never produces, without any reasoning about the code of \(C_O\).
The derivation first combines the premises, by conjoining their pre- and postconditions, into a triple about all three programs (1, 2).
Its postcondition is then weakened to \(\RHyperAssert{\neg(\RefOn{\CName N}{\CName O}{Y})}\), since a final state of component \(\CName O\) that matched the faulty output of component \(\CName N\) would yield a matching final state of \(\CName B\), which the right premise excludes.
As \(\RHyperAssert{\neg(\RefOn{\CName N}{\CName O}{Y})}\) does not mention \(\CName B\), we can soundly remove component \(\CName B\) from the triple (3) with \rname{ProjectU} (\figref{fig:other-rules}), which also replaces the quantifier \(\ExS*{\psi}{\CName B}\) of the precondition by a trivially satisfied quantifier over the values of \(X\).

\paragraph{Transferring properties along refinement.}
A fundamental principle of modular verification is
that refinement preserves \(\forall^*\) properties, such as \(k\)-safety~\cite{clarksonHyperproperties2008}. But it
may break properties with existential quantifiers, since it removes non-determinism,
a phenomenon known as the \emph{refinement paradox}~\cite{jacobDerivationSecureComponents1989}.
Equivalence, \ie{} refinement in both directions, preserves every property.
Since refinement can be expressed as a triple in \logic{}, these two principles become novel proof rules:
\rname{Refine} transfers properties without existential state quantifiers along refinement,
and \rname{BiRefine} transfers every property along equivalence
(where \(X\) is the set of variables that are both read by \(Q\) and written by the programs, and \(Z\) is any finite set of variables):
{\small%
\sbox{\RefineBox}{\(\displaystyle
\inferrule*[right=\RuleName{Refine}]{
  \Triple{\RefOn{i}{j}{Z}}{\HProg{\HAt{i}{C_i}\HSep\HAt{j}{C_j}}}{\RefOn{i}{j}{X}}
  \\\\
  \Triple{P}{\HProg{\HAt{i}{C_j}}}{Q}
  \\
  \NoStateExists{Q}
}{
  \Triple{P}{\HProg{\HAt{i}{C_i}}}{Q}
}
\qquad
\inferrule*[right=\RuleName{BiRefine}]{
  \Triple{\RefOn{i}{j}{Z}\land\RefOn{j}{i}{Z}}{\HProg{\HAt{i}{C_i}\HSep\HAt{j}{C_j}}}{\RefOn{i}{j}{X}\land\RefOn{j}{i}{X}}
  \\\\
  \Triple{P}{\HProg{\HAt{i}{C_j}}}{Q}
}{
  \Triple{P}{\HProg{\HAt{i}{C_i}}}{Q}
}
\)}%
\begin{center}
\ifdim\wd\RefineBox>\linewidth\resizebox{\linewidth}{!}{\usebox{\RefineBox}}\else\usebox{\RefineBox}\fi
\end{center}
}%
\appref{app:refinement-paradox} applies both rules to two implementations of a one-time pad that encrypts a list of message blocks: one draws a fresh key block for every message block and is equivalent to the specification, whereas the other reuses a single key block and only refines it. \rname{Refine} transfers decryption correctness, a \(\forall\) property, to both, but \rname{BiRefine} transfers generalized noninterference~\cite{mcculloughSpecificationsMultiLevelSecurity1987c}, a \(\forall\forall\exists\) property, only to the first one; indeed, the second leaks the XOR of any two message blocks.
\section{\logicLong{}}
\label{sec:logic}

In this section, we make \logic{} precise, by defining its programming language, assertion language, triples, and proof rules. All definitions and theorems of this section are mechanized in Lean.

\subsection{Relational Triples}
\label{sec:logic:language}

\begin{definition}[Program expressions and statements]

Let \(\PVar\) be a type of program variables,
and let \(\PVal\) be a function from program variables to their types,
\ie variable \(x:\PVar\) holds values of type \(\PVal(x)\).
An expression \(e_\tau\) evaluates to a value of type \(\tau\). Expressions are given by
\[
 e_\tau ::= x\mid c\mid e_\alpha\mathbin{\oplus}e_\beta\mid f(e_\alpha)
\]
where \(\alpha,\beta,\tau\) range over types, \(x\) over program variables with \(\PVal(x)=\tau\), \(c\) over values of type \(\tau\), \(\oplus\) over functions of type \(\alpha\to\beta\to\tau\), and \(f\) over functions of type \(\alpha\to\tau\).
The set \(\Stmt\) of statements is given by
\[
 C ::= x:=e_{\PVal(x)} \mid C_1;C_2 \mid C_1+C_2 \mid \Skip
    \mid \Havoc{x} \mid \Assume{b} \mid \While{b}{C}
\]
where \(b\) ranges over Boolean expressions \(e_{\mathbb B}\), which we call \emph{guards}. The statement \(C_1+C_2\) non-deterministically runs \(C_1\) or \(C_2\), and \(\Havoc{x}\) assigns an arbitrary value of \(\PVal(x)\) to \(x\).
We use the abbreviations \(\IfThenElse{b}{C_1}{C_2}\triangleq(\Assume{b};C_1)+(\Assume{\neg b};C_2)\), \(\IfThen{b}{C}\triangleq\IfThenElse{b}{C}{\Skip}\), and \(\Append{x}{e}\triangleq x:=x\Concat[e]\).
\end{definition}

\begin{definition}[States and semantics]
A state maps each program variable to a value of its type:%
\footnote{Following HHL~\cite{dardinierHyperHoareLogic2024a}, our Lean formalization also covers logical variables: a state pairs a program state with a logical state, which programs never modify and assertions may read. We omit logical variables here for simplicity.}
\[
  \State\triangleq(x:\PVar)\to\PVal(x)
\]
We write \(\BigStep{C}{\sigma}{\sigma'}\) to denote the standard big-step
relation of terminating executions (\appref{app:big-step}).
The \emph{collecting semantics} of a statement $C$, for a set of initial states $S$, is defined as
\[
  \Sem{C}(S)\triangleq
  \{\,\sigma'\mid
    \exists\sigma\in S.\ \BigStep{C}{\sigma}{\sigma'}\,\}
\]
\end{definition}

\begin{definition}[Hyper-programs and their semantics]
Let \(\iota\) be a finite index type.\footnote{Our Lean formalization supports infinite index types, and thus infinite hyper-programs.} A \emph{hyper-set} (of states) is a function \(\mathbf S:\iota\to\mathcal P(\State)\), and a \emph{hyper-program} is a partial function \(\mathbf C:\iota\rightharpoonup\Stmt\).
For \(j\in\Dom(\mathbf C)\), we call the program \(\mathbf C(j)\) the \emph{component \(j\) of} \(\mathbf C\). We use boldface font for metavariables denoting hyper-programs and regular font for their components.
For \(J\subseteq\iota\), the family \(\HFam{J}{C}\) is the hyper-program with domain \(J\) whose component \(j\) is \(C_j\).
For distinct indices \(i,j\), we write \(\HProg{\HAt{i}{C_i}\HSep\HAt{j}{C_j}}\) to denote the hyper-program with domain \(\{i,j\}\) whose components \(i\) and \(j\) are \(C_i\) and \(C_j\).
A hyper-program runs each component from its own set of initial states:
\[
  \Sem{\mathbf C}_H(\mathbf S)(j)\triangleq
  \begin{cases}
    \Sem{\mathbf C(j)}(\mathbf S(j))
      &\text{if }j\in\Dom(\mathbf C)\\
    \mathbf S(j)&\text{if }j\notin\Dom(\mathbf C)
  \end{cases}
\]
\end{definition}

\begin{definition}[Hyper-assertions]
A term \(t_\tau\) evaluates to a value of type \(\tau\).
Terms are given by
\[
  t_\tau ::= \SV{\phi}{x} \mid z \mid c
    \mid (t_\alpha,t_\beta) \mid f(t_\alpha)
\]
where \(\alpha,\beta,\tau\) range over types, \(\phi\) over state variables, \(x\) over program variables with \(\PVal(x)=\tau\), \(z\) over quantified variables of type \(\tau\), \(c\) over values of type \(\tau\), and \(f\) over functions of type \(\alpha\to\tau\). The term \(\SV{\phi}{x}\) reads \(x\) in state \(\phi\), and \((t_\alpha,t_\beta)\) has type \(\alpha\times\beta\). Assertions are given by
\[
  F,G ::= t_{\mathbb B} \mid F\land G \mid F\lor G
    \mid \AllS{\phi}{i}F \mid \ExS{\phi}{i}F
    \mid \forall(z:\alpha).\,F \mid \exists(z:\alpha).\,F
\]
where \(i\) ranges over indices in \(\iota\). The state quantifiers bind \(\phi\), and the value quantifiers bind \(z\) at type \(\alpha\).
Assertions may be open: they may have free state variables and free quantified variables. An open assertion is closed either by binding its free variables with quantifiers, or by substituting constants for them: for a quantified variable \(z\) and a value \(v\) of its type, \(\Subst{F}{z}{v}\) replaces \(z\) by \(v\) in \(F\), and for a state variable \(\phi\) and a state \(\sigma\), \(\Subst{F}{\phi}{\sigma}\) replaces each read \(\SV{\phi}{x}\) in \(F\) by%

\(\sigma(x)\). We write \(F_z\) to indicate that the quantified variable \(z\) may occur free in \(F\), and \(F_v\) to denote \(\Subst{F_z}{z}{v}\); for instance, \(I_{n+1}\) is \(I_n\) with \(n+1\) substituted for \(n\).
We define implication as \(F\Rightarrow G\triangleq\neg F\lor G\), and
negation \(\neg F\) recursively by negating Boolean atoms and exchanging conjunction with disjunction and universal with existential quantifiers.
\end{definition}

Our assertion language is highly expressive, since terms may apply arbitrary functions, and value quantifiers may range over arbitrary types. Assertions interact with a hyper-set \(\mathbf S\) only through state quantifiers \(\AllS*{\phi}{i}\) and \(\ExS*{\phi}{i}\), which enables us to express \logic{}'s proof rules with simple syntactic transformations and side conditions.

\begin{definition}[Satisfaction and triples]
\label{def:satisfaction}
\label{def:triples}
An environment \(\rho\) maps state variables to states and quantified variables to values (\appref{app:assertion-semantics}).
For a hyper-set \(\mathbf S\), satisfaction \(\mathbf S\models_\rho F\) is standard on atoms, connectives and value quantifiers (\appref{app:assertion-semantics}), and
\[
\mathbf S\models_\rho\AllS{\phi}{i}F
    \triangleq \forall\psi\in\mathbf S(i).\,
      \mathbf S\models_{\rho[\phi\mapsto\psi]}F
  \qquad
  \mathbf S\models_\rho\ExS{\phi}{i}F
    \triangleq \exists\psi\in\mathbf S(i).\,
      \mathbf S\models_{\rho[\phi\mapsto\psi]}F
\]
A closed assertion \(F\) is evaluated in the empty environment
\(\rho_\emptyset\): \(\mathbf S\models F\triangleq\mathbf S\models_{\rho_\emptyset}F\).
For closed assertions \(F,G,P,Q\) and a hyper-program \(\mathbf C\),
\[
  F\models G\triangleq
    \forall\mathbf S.\ (\mathbf S\models F)\Rightarrow(\mathbf S\models G)
  \qquad
  \Triple{P}{\mathbf C}{Q}
  \triangleq
  \forall\mathbf S.\ (\mathbf S\models P)\Rightarrow
    (\Sem{\mathbf C}_H(\mathbf S)\models Q)
\]
\end{definition}

\begin{theorem}[Disproving triples]
\label{thm:general-disproving}
For every hyper-program \(\mathbf C\) and assertions \(P,Q\),
\[
 \neg\,\Triple{P}{\mathbf C}{Q}
 \iff
 \exists P'.\;(\exists\mathbf S.\,\mathbf S\models P')\land(P'\models P)
   \land\Triple{P'}{\mathbf C}{\neg Q}
\]
\end{theorem}

Intuitively, \(P'\) describes a counterexample to the triple exactly, up to the program variables that \(P\), \(Q\) and \(\mathbf C\) read, so that every output from \(P'\) violates \(Q\).

\subsection{Rules for Loop-free Statements}
\label{sec:logic:syntactic}

The core rules for loop-free statements are shown at the top of \figref{fig:rules}.
The rules for deterministic assignments, non-deterministic assignments, and assumes rely on the syntactic transformations \(\mathcal A^J_{x,e}\), \(\mathcal H^J_x\), and \(\mathcal B^J_b\), defined by the table in \secref{sec:overview:straightline}; the rule for choice uses  \(\SplitTrans\) and \(\ReindexTrans{\pi}\) as
discussed in \secref{sec:overview:conditionals}. All of these transformations are formally defined in \appref{app:transformations}.

We define the sequential composition $\mathbf{C;D}$ of two hyper-programs as a hyper-program that is defined on $\Dom(\mathbf C) \cup \Dom(\mathbf D)$; its component $j$ is
$\mathbf{C}(j);\mathbf{D}(j)$ if both are defined, and otherwise the one that is defined. This definition lets rule~\rname{Seq} handle sequential composition as in Hoare logic.

The above rules, except \rname{Seq}, all apply in \emph{lockstep}.
That is, they apply only to hyper-programs whose components are all statements of the same kind.
This is not a restriction, because \rname{Seq} can align the components of a hyper-program in any way: when \(\Dom(\mathbf C)\) and \(\Dom(\mathbf D)\) are disjoint, \(\mathbf C;\mathbf D\) is their disjoint union, \eg \(\HProg{\HAt{i}{C_i}};\HProg{\HAt{j}{C_j}}\) is \(\HProg{\HAt{i}{C_i}\HSep\HAt{j}{C_j}}\). A proof can thus split each component into statements and group them freely; the proof outline of \figref{fig:overview:recoverable}, for instance, splits the hyper-program of \exref{ex:recoverable-robustness} into its non-deterministic assignments, then its assumes, and finally its assignments, from which \(\CName P\) is absent.

\begin{figure}[t]
\small\renewcommand{\RHHLconn}{2mu}%
\renewcommand{\MathparLineskip}{\lineskiplimit=0.7em\lineskip=0.7em plus 0.2em}%
\par\smallskip\noindent{\normalsize\textbf{Rules for loop-free statements}}\par\vspace{-0.6\baselineskip}%
\begin{mathpar}
\inferrule*[right=\RuleName{Skip}]{ }{\Triple{P}{\HSkip{J}}{P}}
\and
\inferrule*[right=\RuleName{Assign}]{ }{\Triple{\AssignTr{J}{x}{e}{P}}{\Fam{J}{\Cpt x:=\Cpt e}}{P}}
\and
\inferrule*[right=\RuleName{Assume}]{ }{\Triple{\AssumeTr{J}{b}{P}}{\HAssume{J}{\Cpt b}}{P}}
\and
\inferrule*[right=\RuleName{Havoc}]{ }{\Triple{\HavocTr{J}{x}{P}}{\Fam{J}{\Havoc{\Cpt x}}}{P}}
\and
\inferrule*[right=\RuleName{Seq}]{\Triple{P}{\mathbf C}{R}\\\Triple{R}{\mathbf D}{Q}}{\Triple{P}{\mathbf C;\mathbf D}{Q}}
\and
\inferrule*[right=\RuleName{Choice}]{
  \Triple{P}{\BranchFam{J}{C}}{\Split{Q}}
}{
  \Triple{\Reindex{(j,s)\mapsto j}{P}}{\ChoiceFam{J}{C}}{Q}
}
\end{mathpar}
\par\smallskip\noindent{\normalsize\textbf{Structural rules}}\par\vspace{-0.6\baselineskip}%
\begin{mathpar}
\inferrule*[right=\RuleName{Cons}]{P\models P'\\\Triple{P'}{\mathbf C}{Q'}\\Q'\models Q}{\Triple{P}{\mathbf C}{Q}}
\and
\inferrule*[right=\RuleName{True}]{ }{\Triple{P}{\mathbf C}{\top}}
\and
\inferrule*[right=\RuleName{Conj}]{
  \Triple{P_1}{\mathbf C}{Q_1}\\\Triple{P_2}{\mathbf C}{Q_2}
}{\Triple{P_1\land P_2}{\mathbf C}{Q_1\land Q_2}}
\and
\inferrule*[right=\RuleName{Disj}]{
  \Triple{P_1}{\mathbf C}{Q_1}\\\Triple{P_2}{\mathbf C}{Q_2}
}{\Triple{P_1\lor P_2}{\mathbf C}{Q_1\lor Q_2}}
\and
\inferrule*[right=\RuleName{Forall}]{
  \forall v:\alpha.\;\Triple{P_v}{\mathbf C}{Q_v}
}{\Triple{\forall(z:\alpha).\,P_z}{\mathbf C}{\forall(z:\alpha).\,Q_z}}
\and
\inferrule*[right=\RuleName{Exists}]{
  \forall v:\alpha.\;\Triple{P_v}{\mathbf C}{Q_v}
}{\Triple{\exists(z:\alpha).\,P_z}{\mathbf C}{\exists(z:\alpha).\,Q_z}}
\and
\inferrule*[right=\RuleName{Frame}]{
  \Triple{P}{\mathbf C}{Q}
  \\
  \FPV(G)\cap\WR(\mathbf C)=\emptyset
  \\
  \NoStateExistsOn{G}{\Dom(\mathbf C)}
}{\Triple{P\land G}{\mathbf C}{Q\land G}}
\end{mathpar}
\par\smallskip\noindent{\normalsize\textbf{Rules for loops}}\par\vspace{-0.6\baselineskip}%
\begin{mathpar}
\inferrule*[right=\RuleName{WhileForall}]{
  \forall n,m.\;\Triple{(\AllS{\phi}{p}I_n)\land A_m}{\Fam{J}{\bigl(\IfThen{\Cpt b}{\Cpt C}\bigr)^{m(\FamVar)}}}{\AllS{\phi}{p}I_{n+1}}
  \\
  \Admissible{p}{\AllS{\phi}{p}I_n}{A_m}
  \quad
  \forall n,\phi.\;\Triple{I_n\land\neg\SV{\phi}{b_p}}{\HWhile{J}{\Cpt b}{\Cpt C}}{Q}
}{
  \Triple{\AllS{\phi}{p}I_0}
    {\HWhile{J}{\Cpt b}{\Cpt C}}{\AllS{\phi}{p}Q}
}
\and
\inferrule*[right=\RuleName{WhileExists}]{
  \forall n,m,v.\;\Triple{(\ExS{\phi}{p}I_n\land\SV{\phi}{b_p}\land\SV{\phi}{e}=v)\land A_m}{\Fam{J}{\bigl(\IfThen{\Cpt b}{\Cpt C}\bigr)^{m(\FamVar)}}}{\ExS{\phi}{p}I_{n+1}\land\SV{\phi}{e}\prec_m v}
  \\\\
  \Admissible{p}{\ExS{\phi}{p}I_n}{A_m}
  \quad
  \forall n,\phi.\;\Triple{I_n\land\neg\SV{\phi}{b_p}}{\HWhile{J}{\Cpt b}{\Cpt C}}{Q}
  \quad
  {\prec}\text{ well-founded}
}{
  \Triple{\ExS{\phi}{p}I_0}
    {\HWhile{J}{\Cpt b}{\Cpt C}}{\ExS{\phi}{p}Q}
}
\end{mathpar}
\caption[The proof rules of \logic{}.]{The proof rules of \logic{}.
In \rname{Choice}, \(\BranchFam{J}{C}\) runs the two branches of each choice \(C^{\TagL}_j+C^{\TagR}_j\) as components \((j,\TagL)\) and \((j,\TagR)\) (\secref{sec:overview:conditionals}). In \rname{Frame}, \(\FPV(G)\) and \(\WR(\mathbf C)\) are sets of (index, variable) pairs (Apps.~\ref{app:free-vars} and~\ref{app:free-vars-assertions}). In the loop rules, \(C^0\triangleq\Skip\) and \(C^{n+1}\triangleq C;C^n\); their remaining notation is defined in \secref{sec:logic:loops}.}
\label{fig:rules}
\end{figure}

The following theorem expresses that the rules for loop-free statements of \figref{fig:rules} compute a weakest precondition, for any loop-free hyper-program and postcondition:
\begin{theorem}[Weakest precondition for loop-free programs]
\label{thm:loop-free-wp}
For every loop-free hyper-program \(\mathbf C\) (\ie that contains no \(\kw{while}\) statement)
and postcondition $Q$,
there exists a precondition $W$ such that
(1)~$\Triple{W}{\mathbf C}{Q}$ is derivable from the rules for loop-free statements of \figref{fig:rules} alone, and
(2)~$W$ is the weakest precondition of \(\mathbf C\) for \(Q\), \ie for every hyper-set \(\mathbf S\),
\(\Sem{\mathbf C}_H(\mathbf S)\models Q\) iff \(\mathbf S\models W\).
\end{theorem}

Intuitively, we prove this theorem by using \rname{Seq} to align the components statement by statement, so that the lockstep rules apply, and each rule application yields the weakest precondition of its statement, so \(W\) is computed mechanically, by applying the rules backward from \(Q\).

\subsection{Structural Rules}
\label{sec:logic:structural}

The structural rules of \figref{fig:rules} apply to arbitrary hyper-programs. \rname{Cons}, \rname{Conj}, \rname{Disj}, and \rname{True} are as in Hoare logic, and \rname{Forall} and \rname{Exists} distribute value quantifiers over triples. \rname{Frame} adds an assertion \(G\) that the hyper-program cannot invalidate: \(G\) reads no variable that \(\mathbf C\) writes in the same component, and has no existential state quantifier over a component of \(\mathbf C\), since the witness of such a quantifier might not terminate. Further rules, such as the refinement rules used in \secref{sec:overview:compositionality}, are shown in \figref{fig:other-rules} (\appref{app:additional-rules}).

\subsection{Loop Rules}
\label{sec:logic:loops}

As motivated in \secref{sec:overview:loops}, the loop rules share a novel alignment interface, which we define below.

\begin{definition}[Alignment steps and conditions]
\label{def:alignment-interface}
Let \(J\subseteq\iota\).
An \emph{alignment step} for \(J\) is a function \(m:J\to\mathbb N\) with \(m(j)>0\) for \emph{some} \(j\in J\). It runs \(m(j)\) iterations of each component \(j\in J\). We say that an alignment step \emph{advances} \(j\) if \(m(j)>0\).
An \emph{alignment condition} for \(J\) is an assertion \(A_m\), where \(m\) is an alignment step for \(J\); step \(m\) is \emph{active} in a hyper-set \(\mathbf S\) iff \(\mathbf S\models A_m\).
\end{definition}

\begin{definition}[Admissible alignment conditions]
\label{def:admissible}
Let \(A_m\) be an alignment condition for \(J\), \(j\in J\), and \(I_n\) an assertion, the invariant after \(n\) alignment steps. We say that \(A_m\) is \emph{admissible} for \(j\) with respect to \(I_n\), written \(\Admissible{j}{I_n}{A_m}\), iff \(A_m\) is \emph{non-blocking} and \emph{fair} to \(j\):
\[
  \underbrace{\forall n.\;(I_n\models\exists m.\,A_m)}_{\text{non-blocking}}
  \quad\land\quad
  \underbrace{\forall n.\;\exists n'\ge n.\;(I_{n'}\models\exists m.\,m(j)>0\land A_m)}_{\text{fair}}
\]
Some step is active after any number of alignment steps, and a step that advances \(j\) is always eventually active. For \(K\subseteq J\), we write \(\Admissible{K}{I_n}{A_m}\) iff \(\Admissible{j}{I_n}{A_m}\) for all \(j\in K\).
\end{definition}

Any \emph{fixed} alignment \(A_m\triangleq(\forall j \ldotp m(j) = c_j)\) for some constants $c_j > 0$
(such as the lockstep alignment, with \(c_j=1\) for all \(j\)) is trivially admissible for all components, since its step \(c\) is always active and advances every component.
For more complex state-dependent alignments, fairness is typically proved by letting the invariant relate the number \(n\) of alignment steps to the states, as conjunct~\eqref{eq:inv-lengths} of \exref{ex:domain-separation} does: it implies that both sessions have reached \(\Const{END}\) after \(N_0+N_1\) steps, from which point on the step \((1,1,1)\), which advances every component, is active.

The two primitive loop rules of \figref{fig:rules} are dual: \rname{WhileForall} proves \(\AllS{\phi}{p}Q\), \ie \(Q\) for every final state \(\phi\) of component \(p\), by following every execution of \(p\) through the loop, and \rname{WhileExists} proves \(\ExS{\phi}{p}Q\) by following a single one. In both, the state variable \(\phi\), free in the invariant \(I_n\) and in \(Q\), denotes the state of the followed execution. The loops run step by step: step \(m\) runs \(m(j)\) guarded iterations \(\bigl(\IfThen{b_j}{C_j}\bigr)^{m(j)}\) of each component \(j\), which leave the executions that have exited the loop unchanged. Since the alignment condition is non-blocking, an active step always exists, and the first premise ensures that the invariant holds after any number \(n\) of active steps.

To establish \(Q\) for a final state \(\phi\) of \(p\), \rname{WhileForall} follows the execution of \(p\) that ends in \(\phi\). This execution runs finitely many iterations, and since the alignment condition is fair to \(p\), steps that advance \(p\) keep becoming active, so the execution has exited the loop after some number \(n\) of steps, with \(b_p\) false in \(\phi\). The \emph{exit premise} (the third premise) applies at this point: its precondition \(I_n\land\neg\SV{\phi}{b_p}\) holds in the hyper-set reached after these \(n\) steps. Its program is the entire loop, because the other executions, of \(p\) and of the other components, may not have exited yet: running the loop from this hyper-set lets them finish, and reaches the same final hyper-set as the original loop, in which \(Q\) thus holds for this \(\phi\). Only the followed execution must have exited, so admissibility is required for \(p\) only, and executions need not exit after the same number of steps.

\rname{WhileExists} instead follows a witness \(\phi\) of \(\ExS{\phi}{p}I_n\), which may change from step to step, so fairness alone does not ensure that it exits. The rule thus also requires a termination measure \(e\), evaluated in the witness, that decreases along a well-founded order \(\prec\) at every step that advances \(p\) while the witness is in the loop.\footnote{Formally, the first premise requires \(\SV{\phi}{e}\prec_m v\), where \(\prec_m\) is \(\prec\) if \(m(p)>0\), and \(\preceq\) otherwise. Requiring the measure to not increase at steps that do not advance \(p\) is necessary for soundness: such a step leaves the states of \(p\) unchanged, but the witness for the existential may change, which could increase the termination measure.} Since steps that advance \(p\) keep becoming active, the witness exits after finitely many steps, and the exit premise applies as for \rname{WhileForall}.

Since the exit premise fixes \(\phi\), each rule removes the outermost state quantifier of the postcondition, and the exit premise is typically proved by the loop rule for the next one. For instance, \(\AllS{\phi}{0}\ExS{\psi}{1}\AllS{\chi}{2}Q\) is proved by \rname{WhileForall}, \rname{WhileExists}, then \rname{WhileForall}, usually with the same invariant stripped of the removed quantifiers: \(\ExS{\psi}{1}\AllS{\chi}{2}I_n\), \(\AllS{\chi}{2}I_n\), then \(I_n\).

\begin{theorem}[Soundness]
\label{thm:soundness}
For every hyper-program \(\mathbf C\) and assertions \(P\) and \(Q\), if the triple \(\TripleD{P}{\mathbf C}{Q}\) is derivable from the rules of \figref{fig:rules}, then \(\Triple{P}{\mathbf C}{Q}\).
\end{theorem}

The simpler rules \rname{WhileForallExists} and \rname{WhileSync} described in \secref{sec:overview:loops} (\figref{fig:derived-loop-rules}, in the appendix) are derived: \rname{WhileSync} from the rules of \figref{fig:rules} alone, and \rname{WhileForallExists} from these rules, \rname{Transport} (\figref{fig:other-rules}), and basic KAT rewrites~\cite{kozenKleeneAlgebraTests1997}. They are easier to use, since they reason about the executions of all components in \(J\) at once, without an exit premise about the remaining loop. However, they apply only in restricted cases: \rname{WhileForallExists} to \(\forall^+\exists^*\) postconditions, and \rname{WhileSync} when executions are \emph{synchronized}, \ie all executions exit the loop after the same alignment step.\footnote{\rname{WhileSync} as shown is a partial-correctness rule: its postcondition allows every execution to diverge (\(\Box_J\bot\)). A total variant, derived in the same way, drops this disjunct by additionally requiring, as \rname{WhileExists} does, a termination measure for one existentially quantified execution; the timetable case study (\appref{sec:case:recoverable}) uses it.}

The primitive rules, in contrast, are sufficient to prove any valid triple.

\begin{theorem}[Relative completeness]
\label{thm:syntactic-completeness}
For every hyper-program \(\mathbf C\) and assertions \(P\) and \(Q\), if \(\Triple{P}{\mathbf C}{Q}\), then this triple is derivable from the rules of \figref{fig:rules}.
\end{theorem}

As usual, completeness is relative in the sense of Cook~\cite{cookSoundnessCompletenessAxiom1978}: derivations may use any valid entailment as a premise of \rname{Cons}. Since \thmref{thm:loop-free-wp} handles loop-free hyper-programs, the main challenge is loops. For a loop, the proof decomposes the postcondition according to its shape: \rname{Conj} splits a conjunction, \rname{Disj} a disjunction, \rname{Forall} and \rname{Exists} handle value quantifiers, and \rname{WhileForall} and \rname{WhileExists} handle state quantifiers, one at a time. Each loop rule is applied with the lockstep alignment and, as invariant, the weakest precondition of the remaining loop. The proof thus shows that the two primitive loop rules suffice, but not how to align executions: in practice, a well-chosen alignment yields much simpler invariants.
\section{Case Studies}
\label{sec:case-studies}

We have used \logic{} to derive 15 properties of  13 different hyper-programs (made from 19 different individual programs), which are summarized in \tabref{tab:case-studies}: the examples from \secref{sec:overview} and \appref{app:refinement-paradox}, including refutations, and four additional case studies (with programs containing loops, marked with a $\star$ in \tabref{tab:case-studies}).
This is in addition to the four compositional derivations of \secref{sec:overview:compositionality} and \appref{app:refinement-paradox}, which apply \rname{Refine}, \rname{BiRefine} and structural rules (\appref{app:additional-rules}) to other triples.
All derivations are mechanized in Lean.

\begin{table}[t]
  \caption{Proofs mechanized in Lean, by property. Shape: the state quantifiers of the properties proved, each subscripted with the program it ranges over, and \(\neg\) marks the negation of a property, \ie a triple that disproves it. LoC: the number of statements of the hyper-program, summed over its components, counting every statement but sequential composition. Loops: none, a loop in one component only, loops that run the same number of iterations in all executions (synchronized) or not (unsynchronized).}
  \label{tab:case-studies}
  \footnotesize\setlength{\tabcolsep}{3.4pt}
  \begin{tabular}{@{}lllll@{}}
    \toprule
    Property & Hyper-program & Shape & LoC & Loops \\
    \midrule
    Robust declassification & Resend (\figref{fig:overview:declassification}) & \((\forall_1\exists_2\land\forall_2\exists_1)\Rightarrow(\forall_3\exists_4\land\forall_4\exists_3)\) & 32 & none \\
    & \quad old mask logged & \(\neg((\forall_1\exists_2\land\forall_2\exists_1)\Rightarrow(\forall_3\exists_4\land\forall_4\exists_3))\) & 36 & none \\
    & $\star$Login with reset (\appref{sec:case:rd}) & \((\forall_1\exists_2\land\forall_2\exists_1)\Rightarrow(\forall_3\exists_4\land\forall_4\exists_3)\) & 44 & synchronized \\
    \midrule[0.2pt]
    Recoverable robustness & Train transfer (\figref{fig:overview:recoverable}) & \(\exists_1\forall_2\exists_3\) & 8 & none \\
    & $\star$Timetable (\appref{sec:case:recoverable}) & \(\exists_1\forall_2\exists_3\) & 31 & synchronized \\
    \midrule[0.2pt]
    Pareto improvement & Tax reform (\figref{fig:overview:ifsplit}) & \(\exists_1\forall_2\) & 8 & none \\
    \midrule[0.2pt]
    Domain separation & Hash sessions (\figref{fig:overview:loops}) & \(\forall_1\forall_2\exists_3\) & 24 & unsynchronized \\
    & \quad colliding tags & \(\neg(\forall_1\forall_2\exists_3)\) & 24 & unsynchronized \\
    \midrule[0.2pt]
    Refinement & One-time pad \(\CName{I_F}\) (\figref{fig:overview:refinement}) & \(\forall_1\exists_2\land\forall_2\exists_1\) & 11 & one loop \\
    & One-time pad \(\CName{I_R}\) (\figref{fig:overview:refinement}) & \(\forall_1\exists_2\) & 11 & one loop \\
    & & \(\neg(\forall_2\exists_1)\) & 11 & one loop \\
    & $\star$ORHLE benchmark (\appref{sec:case:refutation}) & \(\neg(\forall_1\exists_2)\) & 10 & unsynchronized \\
    \midrule[0.2pt]
    Noninterference & One-time pad \(\CName S\) (\figref{fig:overview:refinement}) & \(\forall_1\forall_1\exists_1\) & 3 & none \\
    \midrule[0.2pt]
    Decryption correctness & One-time pad \(\CName S\) (\figref{fig:overview:refinement}) & \(\forall_1\) & 3 & none \\
    \midrule[0.2pt]
    Unique shadowing & $\star$Chaotic simulation (\exref{ex:shadowing}) & \(\forall_1\exists_2\forall_2\) & 17 & synchronized \\
    \bottomrule
  \end{tabular}
\end{table}

The properties come from different domains, such as security, planning under uncertainty, or numerical analysis. They cover a wide range of quantifier structures, from \(\forall\exists\) and \(\exists\forall\) to \(\exists\forall\exists\), \(\forall\exists\forall\), and implications between conjunctions of \(\forall\exists\) assertions, over up to four programs. Four of the triples disprove a property: their postcondition is the negation of the property, and their precondition is satisfiable, which by \thmref{thm:general-disproving} shows that the property is violated. The proofs use \rname{WhileSync} for synchronized loops; for the others, they apply \rname{WhileExists} to each outermost existential state quantifier, and then \rname{WhileForall} or \rname{WhileForallExists}.

Eleven of these examples go beyond existing relational logics. Since these logics are limited to \(\forall^*\exists^*\) relational properties, ten of the triples cannot be proved with them: robust declassification, recoverable robustness, the Pareto improvement, unique shadowing, and the four refutations. Domain separation can be expressed, but would need prophecy variables~\cite{abadiExistenceRefinementMappings1991,beutnerProphecyVariablesHyperproperty2022} to be proved relationally, since the server must draw \(\PV{F}\) before the sessions answer (\secref{sec:overview:loops}). For space reasons, we present only one case study here, and the other three in \appref{app:case-studies}.

\begin{example}[Unique shadowing of a chaotic simulation]
\label{ex:shadowing}
A numerical simulation of a dynamical system, such as the weather or the motion of planets, applies a map \(f\) repeatedly to an initial point, and records the sequence of points visited, its \emph{trajectory}. Each step introduces a small error, from floating-point rounding or from the discretization of a continuous system. When \(f\) is \emph{chaotic}, it stretches the distance between nearby points, so these errors grow exponentially with the number of steps, and the simulated trajectory quickly diverges from the exact trajectory of the same initial point. Such simulations are nevertheless meaningful, by the shadowing lemma~\cite{bowenEquilibriumStatesErgodic1975}, which is used to validate numerical trajectories~\cite{hammelNumericalOrbitsChaotic1987}: every simulated trajectory stays close to the exact trajectory of a \emph{different} initial point, which \emph{shadows} it. \emph{Unique} shadowing~\cite{goodExpansivityUniqueShadowing2020} adds that this shadow is essentially unique: every exact trajectory that also stays close to the simulation is exponentially close to the shadow.
Unique shadowing is thus a \(\forall\exists\forall\) property.

\begin{figure}[t]
\footnotesize
\[
\begin{array}{@{}c@{}}
  \begin{array}{@{}l@{\ }r@{\ }l@{\ }l@{}}
    (\mathsf{Exp}) & \models\TAssert{\top} & \HProg{\HAt{\CName0}{\PV{y}:=f(\PV{x})}} & \TAssert{\AllS{a}{\CName0}\AllS{b}{\CName0}d(\SV{a}{\PV{x}},\SV{b}{\PV{x}})\le r\Rightarrow\lambda\,d(\SV{a}{\PV{x}},\SV{b}{\PV{x}})\le d(\SV{a}{\PV{y}},\SV{b}{\PV{y}})}\\[0.5em]
    (\mathsf{Cov}) & \models\TAssert{\forall v.\,\ExS{b}{\CName0}\SV{b}{\PV{x}}=v} & \HProg{\HAt{\CName0}{\PV{y}:=f(\PV{x})}} & \TAssert{\AllS{a}{\CName0}\forall v.\,d(v,\SV{a}{\PV{y}})\le\lambda r\Rightarrow(\ExS{b}{\CName0}\SV{b}{\PV{y}}=v\land d(\SV{b}{\PV{x}},\SV{a}{\PV{x}})\le r)}
  \end{array}\\[0.5em]
  \hline\\[-0.5em]
  \Triple[v]{(\AllS{\alpha}{\CName N}\AllS{\beta}{\CName T}\SV{\alpha}{\PV{n}}=\SV{\beta}{\PV{n}})\land(\ExS{\beta}{\CName T}\top)}{%
    \ProgPair{\begin{array}[t]{@{}l@{}}
      \HAt{\CName N}{}\\[0.2em]
      \PV{i}:=0;\ \PV{tr}:=[\PV{x}];\\
      \kw{while}\ (\PV{i}<\PV{n})\ \{\\
      \quad \PV{y}:=f(\PV{x});\\
      \quad \Havoc{\PV{e}};\ \Assume{-\delta\le\PV{e}\le\delta};\\
      \quad \PV{x}:=\PV{y}+\PV{e};\\
      \quad \Append{\PV{tr}}{\PV{x}};\ \PV{i}:=\PV{i}+1\\
      \}
    \end{array}}{\begin{array}[t]{@{}l@{}}
      \HAt{\CName T}{}\\[0.2em]
      \Havoc{\PV{x}};\\
      \PV{i}:=0;\ \PV{tr}:=[\PV{x}];\\
      \kw{while}\ (\PV{i}<\PV{n})\ \{\\
      \quad \PV{y}:=f(\PV{x});\\
      \quad \PV{x}:=\PV{y};\\
      \quad \Append{\PV{tr}}{\PV{x}};\ \PV{i}:=\PV{i}+1\\
      \}
    \end{array}}}{%
    \left[\begin{array}{@{}l@{}}
      \AllS{\phi}{\CName N}\ExS{\psi}{\CName T}d_{\SV{\phi}{\PV{n}}}(\psi,\phi)\le\varepsilon\land\SV{\psi}{\PV{x}}=\SV{\phi}{\PV{x}}\\
      \quad{}\land(\AllS{\chi}{\CName T}d_{\SV{\phi}{\PV{n}}}(\chi,\phi)\le\varepsilon\Rightarrow\forall t.\,0\le t\le \SV{\phi}{\PV{n}}\Rightarrow d(\SV{\chi}{\PV{tr}}[t],\SV{\psi}{\PV{tr}}[t])\le\lambda^{-(\SV{\phi}{\PV{n}}-t)}\,d(\SV{\chi}{\PV{x}},\SV{\phi}{\PV{x}}))
    \end{array}\right]}
\end{array}
\]
\caption{Unique shadowing: every simulation is shadowed by an exact trajectory that hits its endpoint, and every other shadow is exponentially close to it. The points \(\PV{x}\) and \(\PV{y}\) and the quantified variable \(v\) range over \([0,1)\), with addition modulo \(1\), the error \(\PV{e}\) over \(\mathbb R\), and the quantified variable \(t\) over \(\mathbb N\). The triple holds for all \(1<\lambda\), \(r>0\) and \(0\le\delta\le(\lambda-1)r/2\), with \(\varepsilon\triangleq\delta/(\lambda-1)\).}
\label{fig:case:shadowing}
\end{figure}

\figref{fig:case:shadowing} expresses unique shadowing as an \logic{} triple. The points \(\PV{x}\) and \(\PV{y}\) range over \([0,1)\), where addition is modulo \(1\), as on a circle (\eg \(0.9+0.2=0.1\)). Accordingly, the distance between two points is the length of the shorter arc between them, \(d(u,v)\triangleq\min(|u-v|,1-|u-v|)\), so that \(0.05\) and \(0.95\) are only \(0.1\) apart. Component \(\CName N\) simulates \(\PV{n}\) steps of a map \(f\), and models the error of each step as a non-deterministic perturbation \(\PV{e}\in[-\delta,\delta]\), added to the exact result: it thus covers every source of error bounded by \(\delta\), whatever the arithmetic or the discretization that causes it. Component \(\CName T\) runs \(f\) exactly, from an arbitrary (chosen non-deterministically) initial point. Both components perform the same number of iterations \(\PV{n}\), and record the trajectory in the list \(\PV{tr}\).

The distance between two states up to time \(k\) is \(d_k(\alpha,\beta)\triangleq\max_{0\le t\le k}d(\SV{\alpha}{\PV{tr}}[t],\SV{\beta}{\PV{tr}}[t])\). The postcondition expresses that every final state \(\phi\) of \(\CName N\) is shadowed by a final state \(\psi\) of \(\CName T\), whose trajectory stays within \(\varepsilon\) of \(\phi\) and ends exactly at the endpoint of \(\phi\); moreover, every final state \(\chi\) of \(\CName T\) that also stays within \(\varepsilon\) of \(\phi\) is exponentially close to \(\psi\) at earlier times: at time \(t\), their distance is at most \(\lambda^{-(\SV{\phi}{\PV{n}}-t)}\) times their final distance.

The triple holds for every map \(f\) that satisfies the two triples \((\mathsf{Exp})\) and \((\mathsf{Cov})\) about the statement \(\PV{y}:=f(\PV{x})\), at the top of \figref{fig:case:shadowing}. \((\mathsf{Exp})\) states that \(f\) stretches the distance between points closer than \(r\) by a factor of at least \(\lambda\), and \((\mathsf{Cov})\) that every point within \(\lambda r\) of an output is the output of an input within \(r\). For instance, the tripling map \(f(x)\triangleq 3x\bmod 1\) satisfies both, with \(\lambda=3\) and \(r=1/6\).

Since both programs run the same number of iterations, we use \rname{WhileSync}, with the invariant
\[
  \RHyperAssert{\begin{array}{@{}l@{}}
    (\forall v.\,\ExS{\beta}{\CName T}\SV{\beta}{\PV{x}}=v)\land(\AllS{\phi}{\CName N}\forall v.\,d(v,\SV{\phi}{\PV{x}})\le\varepsilon\Rightarrow(\ExS{\psi}{\CName T}\SV{\psi}{\PV{x}}=v\land d_{\SV{\phi}{\PV{i}}}(\psi,\phi)\le\varepsilon))\\
    {}\land(\AllS{\psi}{\CName T}\AllS{\chi}{\CName T}d_{\SV{\psi}{\PV{i}}}(\psi,\chi)\le r\Rightarrow(\forall t\le\SV{\psi}{\PV{i}}.\, d(\SV{\chi}{\PV{tr}}[t],\SV{\psi}{\PV{tr}}[t])\le\lambda^{-(\SV{\psi}{\PV{i}}-t)}\,d(\SV{\chi}{\PV{x}},\SV{\psi}{\PV{x}})))
  \end{array}}
\]
where \(t\) ranges over \(\mathbb N\). The first conjunct states that every point is the value of \(\PV{x}\) in some state of \(\CName T\), so that \((\mathsf{Cov})\) applies; \((\mathsf{Cov})\) preserves it, since the circle is connected. The second conjunct keeps every candidate shadow alive, like the conjunct~\eqref{eq:inv-prophecy} in \secref{sec:overview:loops}: every point within \(\varepsilon\) of the current point of \(\phi\) ends an exact trajectory that has shadowed \(\phi\) so far. Each step prunes the trajectories that leave this neighborhood, and \((\mathsf{Cov})\) and \((\mathsf{Exp})\) preserve the conjunct, since \(\varepsilon+\delta=\lambda\varepsilon\). The third conjunct bounds, at every earlier time, the distance between exact trajectories that stay within \(r\) of each other, and \((\mathsf{Exp})\) preserves it. After the loops, \(v=\SV{\phi}{\PV{x}}\) yields \(\psi\), and every \(\chi\) within \(\varepsilon\) of \(\phi\) is within \(2\varepsilon\le r\) of \(\psi\), so the third conjunct gives the postcondition's bound.

This case study highlights three key strengths of \logic{}. First, the property is a single \(\forall\exists\forall\) triple, which no existing relational logic can prove.
Second, the proof is compositional: the only facts about \(f\) that it uses are the \(\forall\forall\) triple \((\mathsf{Exp})\) and the \(\forall\exists\) triple \((\mathsf{Cov})\), so the result holds for every map that satisfies both.
Third, as in \secref{sec:overview:loops}, the witness is chosen late: the invariant keeps every candidate shadow alive and prunes them step by step, and \(\psi\) is picked only after the loops. Existing logics can express the \(\forall\exists\) part, but would have to choose the initial point of \(\psi\) when \(\CName T\) executes \(\Havoc{\PV{x}}\), before \(\CName N\) makes any error, and would need prophecy variables~\cite{abadiExistenceRefinementMappings1991,beutnerProphecyVariablesHyperproperty2022}.
\end{example}
\section{Related Work}
\label{sec:related-work}

\indent
\emph{Relational program logics.}
Relational Hoare logic (RHL)~\cite{bentonSimpleRelationalCorrectness2004} proves \(\forall\forall\) properties of two programs,
and has been extended in many ways~\cite{naumannThirtySevenYearsRelational2020,yangRelationalSeparationLogic2007,aguirreRelationalLogicHigherorder2017,bartheFormalCertificationCodebased2009a,mazzucatoRelationalHoareLogic2025,amtoftLogicInformationFlow2006a,costanzoSeparationLogicEnforcing2014,ernstSecCSLSecurityConcurrent2019,eilersCommCSLProvingInformation2023a}.
Cartesian Hoare Logic~\cite{sousaCartesianHoareLogic2016}, LHC~\cite{dosualdoProvingHypersafetyCompositionally2022}, and LGTM~\cite{gladshteinMechanisedHypersafetyProofs2024a} generalize RHL to \(\forall^*\) properties of any number of executions, and IRL~\cite{gladshteinInfinitaryRelationalLogic2026} and Unrealizability Logic~\cite{kimUnrealizabilityLogic2023} even reason about infinitely many programs,
while self-composition~\cite{bartheSecureInformationFlow2004} and product programs~\cite{bartheRelationalVerificationUsing2011,eilersModularProductPrograms2019a} reduce \(\forall^*\) properties to properties of a single program.
None of these approaches supports existential quantification over executions.
Logics for \(\forall^*\exists^*\) properties do, but only with this single quantifier alternation, and mostly for two programs~\cite{barthe2SafetyAsymmetricProduct2013,antonopoulosAlgebraAlignmentRelational2023a,nagasamudramAlignmentCompleteRelational2025a,nagasamudramForallExistsRelationalVerification2025,wuEncodeRelational2025,fruminReLoCMechanisedRelational2018};
RHLE~\cite{dickersonRHLEModularDeductive2022}, FEHL~\cite{beutnerAutomatedSoftwareVerification2024}, and HyCo~\cite{corrensonCoinductiveProofsTemporal2025} support \(\forall^k\exists^l\) properties of \(k+l\) programs.
Additionally, existing logics for \(\forall^*\exists^*\) properties resolve the choices of existentially quantified executions eagerly~\cite{dickersonRHLEModularDeductive2022,beutnerAutomatedSoftwareVerification2024,nagasamudramAlignmentCompleteRelational2025a}, so the proofs of \secref{sec:overview:loops} and \exref{ex:shadowing} would need prophecy variables~\cite{abadiExistenceRefinementMappings1991}, which \logic{} does not.
Under-approximate relational logics~\cite{murrayUnderApproximateRelationalLogic2020, murrayCompositionalVulnerabilityDetection2023} support \(\exists\exists\) properties,
while the framework of \citet{maillardNext700Relational2019b} can be instantiated to \(\forall\forall\), \(\forall\exists\), and \(\exists\exists\) properties of two programs.
In all these logics, the quantifier structure is fixed by the judgment.
In contrast, quantifiers are part of the assertions in \logic{} and can thus be nested in any order:
properties such as the violation of a refinement (\(\exists\forall\)), unique shadowing (\(\forall\exists\forall\)), and robust declassification (\(\exists^*\forall^*\exists^*\)), which we prove in \secref{sec:case-studies}, are out of their reach.

\emph{Compositionality.}
Logics for \(\forall^*\exists^*\) properties fix the quantifier structure of their triples, and thus cannot combine properties with different quantifier structures.
Among the logics for \(\forall^*\) properties, LHC~\cite{dosualdoProvingHypersafetyCompositionally2022} decouples the arity of a specification from the number of programs in a triple: the pre- and postcondition of a triple may describe more programs than the triple runs, so that properties of different arities can be combined.
LGTM and IRL adopt this idea, but, like LHC, they cannot express quantifier alternations, such as refinement.
\logic{} also adopts this idea and, since its quantifiers are part of the assertions, combining properties with different quantifier structures is an ordinary derivation.
For instance, a refinement is itself a \(\forall\exists\) triple: \(\forall^*\) properties are transferred along refinements with \rname{Refine}, and arbitrary properties along equivalences with \rname{BiRefine} (\secref{sec:overview:compositionality}).
To our knowledge, no existing program logic provides such rules.

\emph{Reasoning about sets of states.}
\logic{} builds on ideas from Hyper Hoare Logic (HHL)~\cite{dardinierHyperHoareLogic2024a}, in particular assertions that quantify universally and existentially over the states of a set.
However, the assertions of HHL describe a \emph{single} set of states, which limits HHL to \emph{hyperproperties}~\cite{clarksonHyperproperties2008}, whereas those of \logic{} describe an \emph{indexed family} of sets of states, one per program, and thus express \emph{relational} properties.
Proving such properties relies on principles beyond HHL, such as the alignment of different programs and the composition of relational properties.
\logic{} subsumes HHL, since a triple with a single program corresponds to an HHL triple, and is more applicable than HHL even for (non-relational) hyperproperties, in two ways.
First, with \rname{Choice}, a proof relates the executions of different branches of a conditional directly, whereas in HHL, each branch is proved in a separate triple, which requires a more precise, functional specification of each branch; as a consequence, HHL needs an additional rule and semantic assertions to be complete, even for loop-free programs.
Second, with \rname{WhileForall}, postconditions of any quantifier structure, such as \(\forall\exists\forall\), can be proved for loops with unsynchronized executions, whereas HHL's loop rules require either synchronized executions or an \(\exists^*\forall^*\exists^*\) invariant.
Two approaches based on abstract interpretation~\cite{cousotAbstractInterpretationUnified1977} also reason about sets of states, hypercollecting semantics~\cite{assafHypercollectingSemanticsIts2017} and the hyperlogics of Cousot and Wang~\cite{cousotCalculationalDesignHyperlogics2025}, as does Outcome Logic~\cite{zilbersteinOutcomeLogicUnifying2023,zilbersteinOutcomeLogicUnified2025}, whose instance for non-deterministic programs has the same semantics as HHL.
Quantitative weakest hyper pre~\cite{zhangQuantitativeWeakestHyper2024} extends the idea to probability distributions.
HHL itself has been extended to heap-manipulating programs~\cite{gospodinovHyperSeparationLogic2026a} and automated~\cite{dardinierHypraDeductiveProgram2024a}.
All these works consider a single program; automating \logic{} and extending it to heap-manipulating programs are future work.

\emph{Alignment.}
Most relational logics and verifiers align loops in a fixed way: in lockstep or one loop at a time~\cite{bartheRelationalVerificationUsing2011,sousaCartesianHoareLogic2016,dosualdoProvingHypersafetyCompositionally2022,dickersonRHLEModularDeductive2022}, or with a fixed number of iterations per round~\cite{beutnerAutomatedSoftwareVerification2024}.
State-dependent alignments are supported for two programs by asymmetric product programs~\cite{barthe2SafetyAsymmetricProduct2013}, semantic alignment~\cite{churchillSemanticProgramAlignment2019}, BiKAT~\cite{antonopoulosAlgebraAlignmentRelational2023a}, and RHL+ and ERHL+~\cite{nagasamudramAlignmentCompleteRelational2025a},
and for more than two executions by automated verifiers whose scheduler reads the current states of all executions~\cite{shemerPropertyDirectedSelf2019,unnoConstraintBasedRelationalVerification2021,itzhakyHyperpropertyVerificationCHC2024}.
LGTM and IRL align each iteration of one loop with a batch of other programs' executions, fixed at rule application.
To our knowledge, \logic{} is the first program logic in which the alignment of the loops of more than two programs may depend on their current states, even for \(\forall^*\) properties (\secref{sec:logic:loops}).
RHL+ and ERHL+ are moreover alignment complete~\cite{nagasamudramAlignmentCompleteRelational2025a}; alignment completeness of \logic{} is future work.

\emph{Automated relational verification and model checking.}
Automated verifiers for infinite-state programs target \(\forall^*\) properties~\cite{lahiriSYMDIFFLanguageAgnosticSemantic2012,farzanAutomatedHypersafetyVerification2019,pickExploitingSynchronySymmetry2018} or \(\forall^*\exists^*\) properties~\cite{dickersonRHLEModularDeductive2022,beutnerAutomatedSoftwareVerification2024,unnoConstraintBasedRelationalVerification2021}, but not \(\exists\forall\) properties: a failed verification of a \(\forall\exists\) property is not a proof that it is violated, and bounded bug finding~\cite{corrensonFindingHyperbugs2024} refutes such properties for finitely observable programs only.
For finite-state systems, model checkers~\cite{finkbeinerAlgorithmsModelChecking2015,coenenVerifyingHyperliveness2019,hsuBoundedModelChecking2021,beutnerAutoHyperExplicitStateModel2023} for temporal logics such as HyperLTL~\cite{clarksonTemporalLogicsHyperproperties2014} support arbitrary quantifier alternation.
\section*{AI Use}
Anthropic's Claude Code and OpenAI's Codex were used to assist with the Lean mechanization (which includes the case studies), in particular to complete proofs.

\begin{acks}
We thank Hongyi Ling for his help with parts of the project.
\end{acks}

\bibliography{references}

\clearpage
\appendix
\section{Programming Language}
\label{app:definitions}

In this section, we define expression evaluation, terminating executions,
and the variable sets used in rule side conditions for the language of
\secref{sec:logic:language}.

\subsection{Expression evaluation}
\label{app:program-evaluation}

\begin{definition}[Program-expression evaluation]
Expression evaluation in a state \(\sigma:\State\) is defined recursively.
Constants denote their values, and the functions \(f\) and \(\oplus\) are
applied to the values of their arguments:
\[
\begin{array}{@{}l@{\;\triangleq\;}l@{\qquad}l@{\;\triangleq\;}l@{}}
 \Sem{x}_\sigma & \sigma(x)
   & \Sem{e_1\oplus e_2}_\sigma & \oplus(\Sem{e_1}_\sigma)(\Sem{e_2}_\sigma)\\[0pt]
 \Sem{c}_\sigma & c
   & \Sem{f(e)}_\sigma & f(\Sem{e}_\sigma)
\end{array}
\]
\end{definition}

\subsection{Big-step semantics}
\label{app:big-step}

\begin{definition}[Terminating executions]
For \(v:\PVal(x)\), the update \(\sigma[x\mapsto v]\) changes only
\(x\). We abbreviate \(\Sem{e}_\sigma\) by \(e(\sigma)\).
The relation \(\BigStep{C}{\sigma}{\sigma'}\) is the least relation
closed under the following rules; it records only terminating executions.
A failed assume and a diverging loop therefore have no final state.
\begin{mathpar}
 \inferrule{ }{\BigStep{\Skip}{\sigma}{\sigma}}
 \and
 \inferrule{ }{\BigStep{x:=e}{\sigma}{\sigma[x\mapsto e(\sigma)]}}
 \and
 \inferrule{v:\PVal(x)}
   {\BigStep{\Havoc{x}}{\sigma}{\sigma[x\mapsto v]}}
 \and
 \inferrule{b(\sigma)=\mathsf{true}}
   {\BigStep{\Assume{b}}{\sigma}{\sigma}}
 \and
 \inferrule{\BigStep{C_1}{\sigma}{\sigma_1}\\
             \BigStep{C_2}{\sigma_1}{\sigma_2}}
   {\BigStep{C_1;C_2}{\sigma}{\sigma_2}}
 \and
 \inferrule{\BigStep{C_1}{\sigma}{\sigma'}}
   {\BigStep{C_1+C_2}{\sigma}{\sigma'}}
 \and
 \inferrule{\BigStep{C_2}{\sigma}{\sigma'}}
   {\BigStep{C_1+C_2}{\sigma}{\sigma'}}
 \and
 \inferrule{b(\sigma)=\mathsf{false}}
   {\BigStep{\While{b}{C}}{\sigma}{\sigma}}
 \and
 \inferrule{b(\sigma)=\mathsf{true}\\
             \BigStep{C}{\sigma}{\sigma_1}\\
             \BigStep{\While{b}{C}}{\sigma_1}{\sigma_2}}
   {\BigStep{\While{b}{C}}{\sigma}{\sigma_2}}
\end{mathpar}
\end{definition}

\subsection{Free and written variables}
\label{app:free-vars}

For programs and expressions, \(\FPV\) records the program variables
that occur syntactically, and \(\WR\) records those a statement may write.
Assignment targets belong to both sets. For hyper-programs, written
variables are paired with their component indices.

\begin{definition}[Free program variables of program expressions]
\[
\begin{array}{@{}l@{\;\triangleq\;}l@{\qquad}l@{\;\triangleq\;}l@{}}
 \FPV(x)&\{x\}
   & \FPV(e_1\oplus e_2)&\FPV(e_1)\cup\FPV(e_2)\\[0pt]
 \FPV(c)&\emptyset
   & \FPV(f(e))&\FPV(e)
\end{array}
\]
\end{definition}

\begin{definition}[Free and written variables of statements]
For \(\diamond\in\{;,+\}\),
\[
\begin{array}{@{}l@{\;\triangleq\;}l@{\qquad}l@{\;\triangleq\;}l@{}}
 \FPV(x:=e)&\{x\}\cup\FPV(e)
   & \WR(x:=e)&\{x\}\\[0pt]
 \FPV(\Havoc{x})&\{x\}
   & \WR(\Havoc{x})&\{x\}\\[0pt]
 \FPV(\Assume{b})&\FPV(b)
   & \WR(\Assume{b})&\emptyset\\[0pt]
 \FPV(\Skip)&\emptyset
   & \WR(\Skip)&\emptyset\\[0pt]
 \FPV(C\diamond D)&\FPV(C)\cup\FPV(D)
   & \WR(C\diamond D)&\WR(C)\cup\WR(D)\\[0pt]
 \FPV(\While{b}{C})&\FPV(b)\cup\FPV(C)
   & \WR(\While{b}{C})&\WR(C)
\end{array}
\]
For a hyper-program,
\[
 \WR(\mathbf C(j))\triangleq
 \begin{cases}
   \WR(D)&\mathbf C(j)=D\\[0pt]
   \emptyset&j\notin\Dom(\mathbf C),
 \end{cases}
 \qquad
 \WR(\mathbf C)\triangleq\{(j,x)\mid j\in\Dom(\mathbf C),\ x\in\WR(\mathbf C(j))\}
\]
\end{definition}

\section{Assertions}
\label{app:assertions}

In this section, we define evaluation and syntactic operations for the
assertions of \secref{sec:logic:language}. State variables refer to states;
quantified variables range over their declared types.

\subsection{Embedding program expressions}
\label{app:embedding}

\begin{definition}[Embedding program expressions in assertions]
For a state variable \(\phi\), the term \(\SV{\phi}{e}\) evaluates
the program expression \(e\) in that state. It replaces each program
variable \(x\) by \(\SV{\phi}{x}\), preserves constants and function
applications, and replaces a binary application \(e_1\oplus e_2\) by
\(f_{\oplus}((\SV{\phi}{e_1},\SV{\phi}{e_2}))\), where
\(f_{\oplus}(v,w)\triangleq\oplus(v)(w)\).
In particular, a guard \(b\) is embedded as the Boolean assertion
\(\SV{\phi}{b}\).
\end{definition}

\subsection{Assertion semantics}
\label{app:assertion-semantics}

\begin{definition}[Environments and evaluation]
Let \(\Delta\) be the finite set of state variables in scope, and let the finite
map \(\Gamma\) assign a type to each quantified variable in scope.
An environment \(\rho=(\rho_S,\rho_V)\) assigns a state to each
\(\phi\in\Delta\) and a value of type \(\Gamma(z)\) to each
\(z\in\Dom(\Gamma)\):
\[
  \mathsf{Env}(\Delta,\Gamma)\triangleq
  (\Delta\to\State)\times
  \bigl((z:\Dom(\Gamma))\to\Gamma(z)\bigr)
\]
Term evaluation reads these assignments and otherwise follows the term
structure:
\[
\begin{aligned}
  \Sem{\SV{\phi}{x}}_\rho&\triangleq\rho_S(\phi)(x),
  &\qquad \Sem{c}_\rho&\triangleq c\\
  \Sem{z}_\rho&\triangleq\rho_V(z),
  & \Sem{(t_\alpha,t_\beta)}_\rho
    &\triangleq(\Sem{t_\alpha}_\rho,\Sem{t_\beta}_\rho)\\
  \multicolumn{2}{l}{}
  & \Sem{f(t_\alpha)}_\rho&\triangleq f(\Sem{t_\alpha}_\rho)
\end{aligned}
\]
Binding a state \(\psi:\State\) or a value \(v:\alpha\) extends
the corresponding environment; the empty environment interprets closed
assertions:
\[
\begin{aligned}
  \rho[\phi\mapsto\psi]&\triangleq(\rho_S[\phi\mapsto\psi],\rho_V)\\
  \rho[z\mapsto v]&\triangleq(\rho_S,\rho_V[z\mapsto v])\\
  \rho_\emptyset&\triangleq(\emptyset,\emptyset)
    \in\mathsf{Env}(\emptyset,\emptyset)
\end{aligned}
\]
The extended contexts are \(\Delta\cup\{\phi\}\) and
\(\Gamma[z:\alpha]\), respectively. Bound names are renamed when
necessary to keep these extensions capture-avoiding.
\end{definition}

\begin{definition}[Satisfaction]
For a hyper-set \(\mathbf S\) and a typed environment \(\rho\),
satisfaction is defined recursively by
\[
\begin{array}{@{}l@{\;\triangleq\;}l@{}}
  \mathbf S\models_\rho t_{\mathbb B}
    & \Sem{t_{\mathbb B}}_\rho=\mathsf{true}\\
  \mathbf S\models_\rho F\land G
    & (\mathbf S\models_\rho F)\land(\mathbf S\models_\rho G)\\
  \mathbf S\models_\rho F\lor G
    & (\mathbf S\models_\rho F)\lor(\mathbf S\models_\rho G)\\
  \mathbf S\models_\rho\AllS{\phi}{i}F
    & \forall\psi\in\mathbf S(i).\,
      \mathbf S\models_{\rho[\phi\mapsto\psi]}F\\
  \mathbf S\models_\rho\ExS{\phi}{i}F
    & \exists\psi\in\mathbf S(i).\,
      \mathbf S\models_{\rho[\phi\mapsto\psi]}F\\
  \mathbf S\models_\rho\forall(z:\alpha).\,F
    & \forall v:\alpha.\,
      \mathbf S\models_{\rho[z\mapsto v]}F\\
  \mathbf S\models_\rho\exists(z:\alpha).\,F
    & \exists v:\alpha.\,
      \mathbf S\models_{\rho[z\mapsto v]}F
\end{array}
\]
For a closed assertion \(F\), write
\(\mathbf S\models F\triangleq\mathbf S\models_{\rho_\emptyset}F\).
\end{definition}

\subsection{Free variables}
\label{app:free-vars-assertions}

\begin{definition}[Free variables of assertions]
\[
\begin{array}{@{}l@{\;\triangleq\;}l@{\qquad}l@{\;\triangleq\;}l@{}}
 \FPV(\SV{\phi}{x})&\{(\phi,x)\}
   & \FPV(z)&\emptyset\\[0pt]
 \FPV((t_1,t_2))&\FPV(t_1)\cup\FPV(t_2)
   & \FPV(c)&\emptyset\\[0pt]
 \FPV(f(t))&\FPV(t)
   & \multicolumn{2}{l}{}
\end{array}
\]
For assertion terms, \(\FPV\) pairs each program variable with the
state variable through which it is read. A state quantifier replaces its
bound state name by its component index. Thus, for a closed assertion,
\(\FPV\) contains component--variable pairs. The set \(\FC\) records
the components selected by state quantifiers, even if their bound state is
unused. On Boolean atoms, \(\FPV\) is computed on the term using the
clauses above. The other assertion clauses and those for \(\FC\) are
\[
\begin{array}{@{}l@{\;\triangleq\;}l@{\qquad}l@{\;\triangleq\;}l@{}}
 \multicolumn{2}{l}{}
   & \FC(t_{\mathbb B})&\emptyset\\[0pt]
 \FPV(F\land G)&\FPV(F)\cup\FPV(G)
   & \FC(F\land G)&\FC(F)\cup\FC(G)\\[0pt]
 \FPV(F\lor G)&\FPV(F)\cup\FPV(G)
   & \FC(F\lor G)&\FC(F)\cup\FC(G)\\[0pt]
 \FPV(\AllS{\phi}{i}F)&\{(\Subst{n}{\phi}{i},x)\mid(n,x)\in\FPV(F)\}
   & \FC(\AllS{\phi}{i}F)&\{i\}\cup\FC(F)\\[0pt]
 \FPV(\ExS{\phi}{i}F)&\{(\Subst{n}{\phi}{i},x)\mid(n,x)\in\FPV(F)\}
   & \FC(\ExS{\phi}{i}F)&\{i\}\cup\FC(F)\\[0pt]
 \FPV(\forall(z:\alpha).\,F)&\FPV(F)
   & \FC(\forall(z:\alpha).\,F)&\FC(F)\\[0pt]
 \FPV(\exists(z:\alpha).\,F)&\FPV(F)
   & \FC(\exists(z:\alpha).\,F)&\FC(F)
\end{array}
\]
\end{definition}

\subsection{Substitution}
\label{app:substitution}

\begin{definition}[Substitution of a program-variable read]
For a state variable \(\phi\), a program variable \(x\), and an
assertion term \(t:\PVal(x)\), the substitution
\(\Subst{E}{\SV{\phi}{x}}{t}\) replaces reads of \(x\) through
\(\phi\) in a term or assertion \(E\). Before descending under a
binder, its bound name is renamed if it shadows \(\phi\) or would
capture a free variable of \(t\).
\[
\begin{array}{@{}l@{\;\triangleq\;}l@{}}
 \Subst{\SV{\psi}{y}}{\SV{\phi}{x}}{t}
   &\begin{cases}t&\psi=\phi\ \land\ y=x\\[0pt]
                 \SV{\psi}{y}&\text{otherwise}\end{cases}\\[0.4em]
 \Subst{z}{\SV{\phi}{x}}{t}&z\\[0.4em]
 \Subst{c}{\SV{\phi}{x}}{t}&c\\[0.4em]
 \Subst{(u_1,u_2)}{\SV{\phi}{x}}{t}
   &(\Subst{u_1}{\SV{\phi}{x}}{t},\Subst{u_2}{\SV{\phi}{x}}{t})\\[0.4em]
 \Subst{f(u)}{\SV{\phi}{x}}{t}
   &f(\Subst{u}{\SV{\phi}{x}}{t})
\end{array}
\]
Here \(u,u_1,u_2\) range over well-typed terms. On a Boolean atom,
substitution acts on its term by the clauses above. The other assertion
clauses are
\[
\begin{array}{@{}l@{\;\triangleq\;}l@{}}
 \Subst{(F\land G)}{\SV{\phi}{x}}{t}
   &\Subst{F}{\SV{\phi}{x}}{t}\land\Subst{G}{\SV{\phi}{x}}{t}\\[0.4em]
 \Subst{(F\lor G)}{\SV{\phi}{x}}{t}
   &\Subst{F}{\SV{\phi}{x}}{t}\lor\Subst{G}{\SV{\phi}{x}}{t}\\[0.4em]
 \Subst{(\AllS{\psi}{i}F)}{\SV{\phi}{x}}{t}
   &\AllS{\psi}{i}\Subst{F}{\SV{\phi}{x}}{t}\\[0.4em]
 \Subst{(\ExS{\psi}{i}F)}{\SV{\phi}{x}}{t}
   &\ExS{\psi}{i}\Subst{F}{\SV{\phi}{x}}{t}\\[0.4em]
 \Subst{(\forall(z:\alpha).\,F)}{\SV{\phi}{x}}{t}
   &\forall(z:\alpha).\,\Subst{F}{\SV{\phi}{x}}{t}\\[0.4em]
 \Subst{(\exists(z:\alpha).\,F)}{\SV{\phi}{x}}{t}
   &\exists(z:\alpha).\,\Subst{F}{\SV{\phi}{x}}{t}
\end{array}
\]
\end{definition}

\subsection{Syntactic transformations}
\label{app:transformations}

\begin{definition}[Syntactic transformations]
\label{def:primitive-transformations}
\begin{samepage}
Let \(J\subseteq\iota\), \(\pi:\iota\to\iota'\), and let
\(x=(x_j)_{j\in J}\), \(e=(e_j)_{j\in J}\), and
\(b=(b_j)_{j\in J}\) be families of program variables, expressions,
and guards, with \(e_j:\PVal(x_j)\).
The transformations \(\mathcal A^J_{x,e}\), \(\mathcal H^J_x\), and
\(\mathcal B^J_b\) compute preconditions for assignment, havoc, and
assume; \(\SplitTrans\) separates choice branches, and
\(\ReindexTrans{\pi}\) renames components. All five preserve atoms
and recurse through connectives and value quantifiers. On state quantifiers:
\[
\begin{array}{@{}l@{\;}c@{\;}l@{}}
  \AssignTr{J}{x}{e}{\AllS{\phi}{j}F} &\triangleq& \begin{cases}\AllS{\phi}{j}\Subst{\AssignTr{J}{x}{e}{F}}{\SV{\phi}{x_j}}{\SV{\phi}{e_j}}&\text{if }j\in J\\
    \AllS{\phi}{j}\AssignTr{J}{x}{e}{F}&\text{otherwise}\end{cases}\\[0.4em]
  \AssignTr{J}{x}{e}{\ExS{\phi}{j}F} &\triangleq& \begin{cases}\ExS{\phi}{j}\Subst{\AssignTr{J}{x}{e}{F}}{\SV{\phi}{x_j}}{\SV{\phi}{e_j}}&\text{if }j\in J\\
    \ExS{\phi}{j}\AssignTr{J}{x}{e}{F}&\text{otherwise}\end{cases}\\[1.2em]
  \HavocTr{J}{x}{\AllS{\phi}{j}F} &\triangleq& \begin{cases}\AllS{\phi}{j}\forall z.\,\Subst{\HavocTr{J}{x}{F}}{\SV{\phi}{x_j}}{z}&\text{if }j\in J\\
    \AllS{\phi}{j}\HavocTr{J}{x}{F}&\text{otherwise}\end{cases}\\[0.4em]
  \HavocTr{J}{x}{\ExS{\phi}{j}F} &\triangleq& \begin{cases}\ExS{\phi}{j}\exists z.\,\Subst{\HavocTr{J}{x}{F}}{\SV{\phi}{x_j}}{z}&\text{if }j\in J\\
    \ExS{\phi}{j}\HavocTr{J}{x}{F}&\text{otherwise}\end{cases}\\[1.2em]
  \AssumeTr{J}{b}{\AllS{\phi}{j}F} &\triangleq& \begin{cases}\AllS{\phi}{j}\SV{\phi}{b_j}\Rightarrow\AssumeTr{J}{b}{F}&\text{if }j\in J\\
    \AllS{\phi}{j}\AssumeTr{J}{b}{F}&\text{otherwise}\end{cases}\\[0.4em]
  \AssumeTr{J}{b}{\ExS{\phi}{j}F} &\triangleq& \begin{cases}\ExS{\phi}{j}\SV{\phi}{b_j}\land\AssumeTr{J}{b}{F}&\text{if }j\in J\\
    \ExS{\phi}{j}\AssumeTr{J}{b}{F}&\text{otherwise}\end{cases}\\[1.2em]
  \Split{\AllS{\phi}{j}F} &\triangleq& (\AllS{\phi}{(j,\TagL)}\Split{F})\land(\AllS{\phi}{(j,\TagR)}\Split{F})\\[0.4em]
  \Split{\ExS{\phi}{j}F} &\triangleq& (\ExS{\phi}{(j,\TagL)}\Split{F})\lor(\ExS{\phi}{(j,\TagR)}\Split{F})\\[1.2em]
  \Reindex{\pi}{\AllS{\phi}{j}F} &\triangleq& \AllS{\phi}{\pi(j)}\Reindex{\pi}{F}\\[0.4em]
  \Reindex{\pi}{\ExS{\phi}{j}F} &\triangleq& \ExS{\phi}{\pi(j)}\Reindex{\pi}{F}
\end{array}
\]
Here \(z:\PVal(x_j)\) is fresh, embedded expressions use
\appref{app:embedding}, and substitutions are capture-avoiding
(\appref{app:substitution}). Outside \(J\), assignment, havoc, and
assume preserve the state binder and transform its body recursively.
Splitting changes the index type to \(\iota\times\Tags\): a universal
state quantifier checks both branches, while an existential one chooses a
branch. Reindexing changes the index type to \(\iota'\).
\end{samepage}
\end{definition}
\section{Additional Structural Rules}
\label{app:additional-rules}

\figref{fig:other-rules} shows refinement and component-transformation
rules that simplify proofs but are not needed for completeness.

The rules \rname{Refine} and \rname{BiRefine} transfer a property from
\(C_j\) to \(C_i\) using, respectively, refinement and mutual
refinement, as in \secref{sec:overview:compositionality}.
Only written variables that the postcondition reads at \(i\) need to be
compared in the final states; these form \(X\).
One-way refinement preserves postconditions without existential state
quantifiers, while mutual refinement permits arbitrary postconditions.

The remaining rules manipulate components and assertions.
\rname{Transport} changes indices along \(\pi\), where
\(\mathbf D[\pi](j)\triangleq\mathbf D(\pi(j))\).
\rname{Specialize} restricts both assertions to states satisfying guards
that the program cannot change.
\rname{Drop} removes executed components absent from the postcondition;
\(\mathbf C\HDisjointUnion\mathbf D\) denotes union of hyper-programs
with disjoint domains.
\rname{ProjectU} removes the components of \(\mathbf C\) even when the assertions mention them.
Its side condition applies to \(P\) and \(Q\) as written, negation being pushed inward (\secref{sec:logic:language}).
For a set \(K\) of indices and an assertion \(A\) without \(\AllS*{\phi}{i}\) for \(i\in K\), the assertion \(\ProjTrans{K}(A)\) replaces each subformula \(\ExS{\phi}{i}F\) with \(i\in K\) by \(\exists v.\,F'\), where \(v\) ranges over tuples of values of the finitely many variables \(x\) that \(F\) reads as \(\SV{\phi}{x}\), and \(F'\) is \(F\) with each such read replaced by the component of \(v\) for \(x\).
Thus \(\ProjTrans{K}(A)\) holds in \(\mathbf S\) iff \(A\) holds once the state sets of the components in \(K\) are enlarged to all states.

\begin{figure}[htbp]
\footnotesize\renewcommand{\RHHLconn}{2mu}
\par\smallskip\noindent{\normalsize\textbf{Refinement}}\par
\begin{mathpar}
\inferrule*[right=\RuleName{Refine}]{
  \Triple{\AllS{\phi}{i}\ExS{\psi}{j}\phi\AgreeOn{Z}\psi}
    {\HProg{\HAt{i}{C_i}\HSep\HAt{j}{C_j}}}
    {\AllS{\phi}{i}\ExS{\psi}{j}\phi\AgreeOn{X}\psi}
  \\\\
  \Triple{P}{\HProg{\HAt{i}{C_j}}}{Q}
  \\
  \NoStateExists{Q}
  \\
  X=\{x\mid(i,x)\in\FPV(Q)\}\cap(\WR(C_i)\cup\WR(C_j))
  \\
  i\ne j
}{\Triple{P}{\HProg{\HAt{i}{C_i}}}{Q}}
\and
\inferrule*[right=\RuleName{BiRefine}]{
  \Triple[v]{(\AllS{\phi}{i}\ExS{\psi}{j}\phi\AgreeOn{Z}\psi)
      \land(\AllS{\phi}{j}\ExS{\psi}{i}\phi\AgreeOn{Z}\psi)}
    {\HProg{\HAt{i}{C_i}\HSep\HAt{j}{C_j}}}
    {(\AllS{\phi}{i}\ExS{\psi}{j}\phi\AgreeOn{X}\psi)
      \land(\AllS{\phi}{j}\ExS{\psi}{i}\phi\AgreeOn{X}\psi)}
  \\\\
  \Triple{P}{\HProg{\HAt{i}{C_j}}}{Q}
  \\
  X=\{x\mid(i,x)\in\FPV(Q)\}\cap(\WR(C_i)\cup\WR(C_j))
  \\
  i\ne j
}{\Triple{P}{\HProg{\HAt{i}{C_i}}}{Q}}
\end{mathpar}
\par\medskip\noindent{\normalsize\textbf{Other structural rules}}\par
\begin{mathpar}
\inferrule*[right=\RuleName{Transport}]{
  \Triple{A}{\mathbf C}{B}
  \\
  \mathbf D[\pi]=\mathbf C
}{\Triple{\Reindex{\pi}{A}}{\mathbf D}{\Reindex{\pi}{B}}}
\and
\inferrule*[right=\RuleName{Specialize}]{
  \Triple{P}{\mathbf C}{Q}
  \\
  \forall j\in J.\;\FPV(b_j)\cap\WR(\mathbf C(j))=\emptyset
}{\Triple{\AssumeTr{J}{b}{P}}{\mathbf C}{\AssumeTr{J}{b}{Q}}}
\and
\inferrule*[right=\RuleName{Drop}]{
  \Triple{P}{\mathbf C\HDisjointUnion\mathbf D}{Q}
  \\
  \FC(Q)\cap\Dom(\mathbf C)=\emptyset
}{\Triple{P}{\mathbf D}{Q}}
\and
\inferrule*[right=\RuleName{ProjectU}]{
  \Triple{P}{\mathbf C\HDisjointUnion\mathbf D}{Q}
  \\
  \text{no }\forall\langle{-}\rangle_{i}\text{ in }P\text{ or }Q\text{ for }i\in\Dom(\mathbf C)
}{\Triple{\ProjTrans{\Dom(\mathbf C)}(P)}{\mathbf D}{\ProjTrans{\Dom(\mathbf C)}(Q)}}
\end{mathpar}
\caption{Additional structural rules of \logic{}: refinement and
component transformations. In \rname{Refine} and \rname{BiRefine}, \(\phi\AgreeOn{X}\psi\) means that \(\phi\) and \(\psi\) agree on the variables in \(X\), and \(Z\) is any finite set of program variables. Notation and side conditions are explained
in \appref{app:additional-rules}.}
\label{fig:other-rules}
\end{figure}
\section{Derived Loop Rules}
\label{app:derived-loop-rules}

\figref{fig:derived-loop-rules} shows three rules derived from the
primitive loop rules, structural rules, and KAT rewrites.
They use the alignment interface of \defref{def:alignment-interface}.
For \(J\subseteq\iota\) and guards \(b=(b_j)_{j\in J}\), write
\(\Box_J b\triangleq\bigwedge_{j\in J}\AllS{\phi}{j}\SV{\phi}{b_j}\).
Thus \(\Box_J b\) requires every state of each selected component to
satisfy its guard, and \(\Box_J\bot\) states that all selected
components are empty.

The rule \rname{WhileSync} preserves an invariant while all guards agree
at each alignment boundary. At exit, either the invariant holds at some
finite stage or every selected component is empty.
The rule \rname{WhileSyncTot} excludes the latter outcome by following
one existential witness of component \(p\), with a variant that decreases
whenever the alignment advances \(p\). Admissibility ensures progress,
and synchronized guards ensure that the witness exits at the common exit
step. Its assertion \(P_n\) may have \(\phi\) and \(n\) free.
This rule follows from \rname{WhileSync}, \rname{WhileExists},
\rname{Conj}, and \rname{Cons}.

The rule \rname{WhileForallExists} accumulates an exit assertion
\(Q_n\) for each stage. Its side condition \(\mathsf{antitone}(Q_n)\) ensures that \(Q_n\) only becomes stronger as \(n\) grows, that is, \(Q_{n+1}\models Q_n\).
It is checked syntactically: \(n\) may occur only as the first argument of atoms \(f(n,e)\), with \(n\) not in \(e\), where \(f\) is antitone in its first argument, that is, \(f(n',c)\Rightarrow f(n'',c)\) whenever \(n''\le n'\).

\begin{figure}[htbp]
\footnotesize\renewcommand{\RHHLconn}{2mu}
\begin{mathpar}
\inferrule*[right=\RuleName{WhileSync}]{
  \Admissible{J}{I_n}{A_m}
  \\\\
  \forall n,m.\;\Triple{I_n\land\Box_J b\land A_m}{\Fam{J}{\bigl(\IfThen{\Cpt b}{\Cpt C}\bigr)^{m(\FamVar)}}}{I_{n+1}\land(\Box_J b\lor\Box_J(\neg b))}
}{
  \Triple{I_0\land(\Box_J b\lor\Box_J(\neg b))}
    {\HWhile{J}{\Cpt b}{\Cpt C}}
    {((\exists n.\,I_n)\lor\Box_J\bot)\land\Box_J(\neg b)}
}
\and
\inferrule*[right=\RuleName{WhileSyncTot}]{
  p\in J
  \quad \prec\text{ well-founded}
  \\
  \Admissible{J}{I_n}{A_m}
  \\
  \forall n,m.\;\Triple{I_n\land\Box_J b\land A_m}
    {\Fam{J}{\bigl(\IfThen{\Cpt b}{\Cpt C}\bigr)^{m(\FamVar)}}}
    {I_{n+1}\land(\Box_J b\lor\Box_J(\neg b))}
  \\\\
  \forall n,m,v.\;\Triple{I_n\land\Box_J b\land A_m\land(\ExS*{\phi}{p}.P_n\land\SV{\phi}{e}=v)}{\Fam{J}{\bigl(\IfThen{\Cpt b}{\Cpt C}\bigr)^{m(\FamVar)}}}{\ExS*{\phi}{p}.P_{n+1}\land\SV{\phi}{e}\prec_m v}
}{
  \Triple{I_0\land(\Box_J b\lor\Box_J(\neg b))\land(\ExS{\phi}{p}P_0)}
    {\HWhile{J}{\Cpt b}{\Cpt C}}{(\exists n.\,I_n)\land\Box_J(\neg b)}
}
\and
\inferrule*[right=\RuleName{WhileForallExists}]{
  \Admissible{J}{I_n}{A_m}
  \\
  \forall n,m.\;\Triple{I_n\land A_m}{\Fam{J}{\bigl(\IfThen{\Cpt b}{\Cpt C}\bigr)^{m(\FamVar)}}}{I_{n+1}}
  \\
  \forall n.\;\Triple{I_n}{\HAssume{J}{\neg\Cpt b}}{Q_n}
  \\
  \mathsf{antitone}(Q_n)
  \\
  \NoFAEOn{J}{Q_n}
}{
  \Triple{I_0}{\HWhile{J}{\Cpt b}{\Cpt C}}{(\forall n.\,Q_n)\land\Box_J(\neg b)}
}
\end{mathpar}
\caption{Derived loop rules of \logic{}.
In \rname{WhileSyncTot},
\(w\prec_m v\triangleq w\prec v\lor(m(p)=0\land w=v)\).
Admissibility is defined in \defref{def:admissible};
\(\Box_J b\) and antitonicity are explained
in \appref{app:derived-loop-rules}.}
\label{fig:derived-loop-rules}
\end{figure}
\section{One-Time Pad and Key Reuse}
\label{app:refinement-paradox}

This appendix details the example of \secref{sec:overview:compositionality}, which applies the rules \rname{Refine} and \rname{BiRefine} to two implementations of a one-time pad.

\begin{figure}[t]
\footnotesize
\begin{subfigure}[b]{0.5\textwidth}
\centering
\(
\begin{array}{@{}c@{}}
  \RHyperAssert{[\RefOn{\CName{I_F}}{\CName S}{\PV{h}}\land\RefOn{\CName S}{\CName{I_F}}{\PV{h}}]}
  \\[0.3em]
  \OtpProgs
  \\[0.3em]
  \RHyperAssert{[\RefOn{\CName{I_F}}{\CName S}{\PV{k},\PV{y}}\land\RefOn{\CName S}{\CName{I_F}}{\PV{k},\PV{y}}]}
\end{array}
\)
\caption{Fresh key blocks.}
\label{fig:overview:refinement-otp}
\end{subfigure}%
\hfill
\begin{subfigure}[b]{0.49\textwidth}
\centering
\(
\begin{array}{@{}c@{}}
  \RHyperAssert{[\RefOn{\CName{I_R}}{\CName S}{\PV{h}}]}\qquad\RHyperAssertNeg{[\ExS{\phi}{\CName S}|\SV{\phi}{\PV{h}}|\ge 2]}
  \\[0.3em]
  \ReuseProgs
  \\[0.3em]
  \RHyperAssert{[\RefOn{\CName{I_R}}{\CName S}{\PV{k},\PV{y}}]}\qquad\RHyperAssertNeg{[\neg(\RefOn{\CName S}{\CName{I_R}}{\PV{k},\PV{y}})]}
\end{array}
\)
\caption{Key reuse.}
\label{fig:overview:refinement-leak}
\end{subfigure}
\caption{Two implementations of a one-time pad \(S\) (\exref{ex:refinement-paradox}).
Preconditions are above and postconditions below the hyper-program: (a) shows one triple, and (b) two triples about the same hyper-program, one in blue and one in red. Highlighted: where the implementations differ.
Fix a block width \(\ell>0\). The secret \(\PV{h}\), the key \(\PV{k}\), and the output \(\PV{y}\) are lists of blocks of \(\ell\) bits; \(\oplus\) applies blockwise to lists and bitwise to blocks.
}
\label{fig:overview:refinement}
\end{figure}

\begin{example}[One-time pad and key reuse]
\label{ex:refinement-paradox}
\figref{fig:overview:refinement} shows two implementations of an abstract one-time pad, specified by component $\CName S$, which encrypts a list of blocks \(\PV{h}\) with a non-deterministic key \(\PV{k}\) of the same length: Component $\CName I_F$ draws a fresh key block for every element of \(\PV{h}\), whereas component $\CName I_R$ draws a single key block and reuses it for every element.
Both refine component $\CName S$ (blue), but only $\CName I_F$ is equivalent to $\CName S$: $\CName S$ does not refine $\CName I_R$ (red).

Since component $\CName S$ has no loop, it is straightforward to prove that it satisfies two properties:%
\footnote{As postconditions of triples about $\CName S$, with precondition \(\top\) for decryption correctness, and \(\RHyperAssert{\AllS{\phi}{\CName S}\AllS{\phi'}{\CName S}|\SV{\phi}{\PV{h}}|=|\SV{\phi'}{\PV{h}}|}\) (all secrets have the same length) for generalized noninterference.}
\emph{decryption correctness} (the key recovers the secret from the output), \(\RHyperAssert{\AllS{\phi}{\CName S}\SV{\phi}{\PV{y}}\oplus\SV{\phi}{\PV{k}}=\SV{\phi}{\PV{h}}}\),
and \emph{generalized noninterference}~\cite{mcculloughSpecificationsMultiLevelSecurity1987c}
(the output reveals nothing about the secret):
\[
  \RHyperAssert{\AllS{\phi}{\CName S}\AllS{\phi'}{\CName S}\ExS{\psi}{\CName S}\SV{\psi}{\PV{h}}=\SV{\phi}{\PV{h}}\land\SV{\psi}{\PV{y}}=\SV{\phi'}{\PV{y}}}
\]
Decryption correctness is a \(\forall\) property, so \rname{Refine} transfers it to both implementations.
But generalized noninterference is a \(\forall \forall \exists\) property, so it can  be transferred only to component $\CName I_F$ by \rname{BiRefine}.
And indeed, $\CName I_R$ violates it, since one can XOR, for example, the first two blocks of its output, which cancels the reused key block, and leaks information about the secret: \(\PV{y}[0]\oplus\PV{y}[1]=\PV{h}[0]\oplus\PV{h}[1]\).
\end{example}
\section{Additional Case Studies}
\label{app:case-studies}

The remaining case studies of \tabref{tab:case-studies} illustrate
refutation with diverging loops, robust declassification across four
components, and recovery chosen after an adversarial scenario.

\subsection{Disproving Refinement: an ORHLE Benchmark}
\label{sec:case:refutation}

\begin{figure}[t]
\footnotesize
\[
  \Triple[v]{\ExS{\rho}{\CName R}\top}{%
    \ProgPair{\begin{array}[t]{@{}l@{}}\HAt{\CName R}{}\\[0.2em]\PV{sum}:=0;\\\kw{while}\ (\PV{sum}\le 100)\ \{\\\quad \Havoc{\PV{r}};\ \Assume{0\le\PV{r}<\Diff{11}};\\\quad \PV{sum}:=\PV{sum}+\PV{r}\\\}\end{array}}{\begin{array}[t]{@{}l@{}}\HAt{\CName O}{}\\[0.2em]\PV{sum}:=0;\\\kw{while}\ (\PV{sum}\le 100)\ \{\\\quad \Havoc{\PV{r}};\ \Assume{0\le\PV{r}<\Diff{10}};\\\quad \PV{sum}:=\PV{sum}+\PV{r}\\\}\end{array}}}{%
    \ExS{\rho}{\CName R}\AllS{o}{\CName O}\SV{\rho}{\PV{sum}}\neq\SV{o}{\PV{sum}}}
\]
\caption{Disproving ORHLE's loop refinement.}
\label{fig:case:refutation}
\end{figure}

The ORHLE benchmark \path{api-refinement/loop-nonrefinement.imp}
asks whether \(\CName R\) refines \(\CName O\)
\cite{dickersonRHLEModularDeductive2022}.
Both programs in \figref{fig:case:refutation} accumulate random integers
until \(\PV{sum}>100\). Component \(\CName R\) draws from
\(\{0,\dots,10\}\), whereas \(\CName O\) draws from
\(\{0,\dots,9\}\). Refinement would require
\[
  \AllS{\rho}{\CName R}\ExS{o}{\CName O}
  \SV{\rho}{\PV{sum}}=\SV{o}{\PV{sum}}
\]
It fails: \(\CName R\) can draw \(10\) eleven times and finish at
\(110\), while \(\CName O\) finishes at most at \(109\).
The displayed triple proves the negation of refinement. Its satisfiable
precondition requires only an initial state for \(\CName R\), since
both programs initialize their totals and the universal postcondition is
vacuous if \(\CName O\) has no final state.

ORHLE's failure to verify the benchmark does not establish this violation,
and the symbolic executor of~\cite{corrensonFindingHyperbugs2024} cannot
handle its potentially diverging loops. Both programs can draw \(0\)
forever. In \logic{}, only the existential witness must terminate;
diverging executions contribute no states to the universal quantifier.
The proof also allows the two components to exit after different numbers
of iterations.

After initialization by \rname{Assign}, \rname{WhileExists} follows a
witness \(\rho\) of \(\CName R\) that always draws \(10\).
It uses lockstep alignment, \(m(\CName R)=m(\CName O)=1\), the
natural-valued variant \(\max(0,110-\SV{\rho}{\PV{sum}})\), and the
invariant
\[
  \RHyperAssert{\ExS{\rho}{\CName R}\SV{\rho}{\PV{sum}}\bmod 10=0\land(\AllS{o}{\CName O}\SV{o}{\PV{sum}}<\SV{\rho}{\PV{sum}}\lor\SV{o}{\PV{sum}}=\SV{\rho}{\PV{sum}}=0)}
\]
The equality disjunct covers initialization. In each advancing round,
\(\rho\) adds \(10\), while any still-running execution of
\(\CName O\) adds at most \(9\); exited executions keep their totals.
The invariant is preserved and the variant decreases by \(10\).

At the witness's exit, fix its final state \(\sigma\).
The exit premise handles the remaining iterations of \(\CName O\)
with \rname{WhileForall}, reusing the invariant's body with the
existential quantifier removed and \(\rho\) replaced by \(\sigma\):
\[
  \RHyperAssert{\SV{\sigma}{\PV{sum}}\bmod 10=0\land(\AllS{o}{\CName O}\SV{o}{\PV{sum}}<\SV{\sigma}{\PV{sum}}\lor\SV{o}{\PV{sum}}=\SV{\sigma}{\PV{sum}}=0)}
\]
Since \(\SV{\sigma}{\PV{sum}}>100\) and its total is a multiple of
ten, \(\SV{\sigma}{\PV{sum}}\ge110\), so the equality disjunct is
impossible. A running execution of \(\CName O\) ends its next round
at most at \(109<\SV{\sigma}{\PV{sum}}\); an exited one is unchanged.
The fixed state's divisibility condition is unchanged as well, so the
whole invariant is preserved. No variant is needed for these universally
quantified executions.
By \rname{Cons}, this invariant entails the postcondition \(\AllS{o}{\CName O}\SV{\sigma}{\PV{sum}}\ne\SV{o}{\PV{sum}}\).
\subsection{Robust Declassification}
\label{sec:case:rd}

\begin{figure}[t]
\footnotesize
\[
  \mathsf{eq}_X(i,j)\triangleq
    \RHyperAssert{(\AllS{\sigma_i}{i}\ExS{\sigma_j}{j}\SV{\sigma_i}{X}=\SV{\sigma_j}{X})
    \land(\AllS{\sigma_j}{j}\ExS{\sigma_i}{i}\SV{\sigma_i}{X}=\SV{\sigma_j}{X})}
\]
\[
\begin{array}{@{}c@{}}
  \Triple{\ExS{\sigma}{\CName1}\top}{\HProg{\HAt{\CName1}{\PV{r}:=a(\PV{log})}}}{\ExS{\sigma}{\CName1}\top}\quad\text{(Tot)}\\
  \noalign{\vskip 0.4em}\hline\noalign{\vskip 0.6em}
  \Triple[v]{\mathsf{eq}_{\PV{p},\PV{h}}(\CName1,\CName3)\land\mathsf{eq}_{\PV{p},\PV{h}}(\CName2,\CName4)}
  {\ProgPair{\begin{array}[t]{@{}l@{}}\HAt{\CName1,\CName2}{}\\[0.2em]
      \PV{log}:=[\,];\\
      \PV{i}:=0;\\
      \kw{while}\ (\PV{i}<\Const{n})\ \{\\
      \quad \Havoc{\PV{g}};\\
      \quad \Append{\PV{log}}{(\PV{g},\PV{g}=\PV{p})};\\
      \quad \PV{r}:=\Diff{a}(\PV{log});\\
      \quad \kw{if}\ (\PV{r})\ \{\\
      \qquad \Havoc{\PV{k}};\\
      \qquad \PV{p}:=\PV{h}\oplus\PV{k};\\
      \qquad \Append{\PV{log}}{\mathsf{reset}}\\
      \quad \};\\
      \quad \PV{i}:=\PV{i}+1\\
      \}\end{array}}
    {\begin{array}[t]{@{}l@{}}\HAt{\CName3,\CName4}{}\\[0.2em]
      \PV{log}:=[\,];\\
      \PV{i}:=0;\\
      \kw{while}\ (\PV{i}<\Const{n})\ \{\\
      \quad \Havoc{\PV{g}};\\
      \quad \Append{\PV{log}}{(\PV{g},\PV{g}=\PV{p})};\\
      \quad \PV{r}:=\Diff{a'}(\PV{log});\\
      \quad \kw{if}\ (\PV{r})\ \{\\
      \qquad \Havoc{\PV{k}};\\
      \qquad \PV{p}:=\PV{h}\oplus\PV{k};\\
      \qquad \Append{\PV{log}}{\mathsf{reset}}\\
      \quad \};\\
      \quad \PV{i}:=\PV{i}+1\\
      \}\end{array}}}
  {\mathsf{eq}_{\PV{log}}(\CName1,\CName2)\Rightarrow\mathsf{eq}_{\PV{log}}(\CName3,\CName4)}
\end{array}
\]
\caption{A login with password reset, robust against every attack \(a'\).}
\label{fig:case:rd}
\end{figure}

The login of \figref{fig:case:rd} makes \(\Const n\) password guesses
in each completed run, with \(\Const n\in\mathbb N\) fixed across all
four components. The password \(\PV p\), secret \(\PV h\), guess
\(\PV g\), and reset key \(\PV k\) are \(w\)-bit words.
The public log records each guess and its success bit; the comparison
result is declassified, and guesses are endorsed.
Its events are attempts \((g,b)\in\mathbb B^w\times\mathbb B\) or
\(\mathsf{reset}\), with \(\PV{log}\in\mathsf{Ev}^*\).
After each guess, the attack chooses whether to reset:
\(\PV r:=a(\PV{log})\) abbreviates
\(\Havoc{\PV r};\ \Assume{\PV r\in a(\PV{log})}\), for
\(a\subseteq\mathsf{Ev}^*\times\mathbb B\).
A reset draws a fresh key, sets \(\PV p:=\PV h\oplus\PV k\), and
logs the reset; the key is sent to the user out of band.
Components \(\CName1,\CName2\) use \(a\), and
\(\CName3,\CName4\) use \(a'\).

Here \(\mathsf{eq}_X(i,j)\) equates the sets of joint values of
\(X\) in components \(i,j\). The precondition matches the initial
password--secret sets across attacks. The postcondition expresses robust
declassification~\cite{zdancewicRobustDeclassification2001,myersEnforcingRobustDeclassification2006}:
indistinguishability under \(a\) implies indistinguishability under
\(a'\), so controlling resets reveals no additional information.
Only \(a\) must satisfy (Tot); \(a'\) may be partial.

One application of \rname{WhileSync} handles all four loops in lockstep,
with invariant
\[
\RHyperAssert{\begin{aligned}
 &\bigl(\exists(t:\mathbb N).\,
   (\AllS{\sigma}{\CName1}\SV{\sigma}{\PV{i}}=t)
   \land(\AllS{\sigma}{\CName2}\SV{\sigma}{\PV{i}}=t)
   \land(\AllS{\sigma}{\CName3}\SV{\sigma}{\PV{i}}=t)
   \land(\AllS{\sigma}{\CName4}\SV{\sigma}{\PV{i}}=t)\bigr)\\[0.3em]
 &{}\land\bigl(\mathsf{eq}_{\PV{log}}(\CName1,\CName2)
          \Rightarrow\mathsf{eq}_{\PV{log}}(\CName3,\CName4)\bigr)
   \land\bigl(\mathsf{eq}_{\PV{log},\PV{p}}(\CName1,\CName2)
          \Rightarrow\mathsf{eq}_{\PV{log},\PV{p}}(\CName3,\CName4)\bigr)
\end{aligned}}
\]
The common counter synchronizes the guards. The first implication is the
postcondition; the second preserves the joint log--password information
needed for the next iteration. Initialization establishes all three
conjuncts from the precondition.

The key observation is that equal new log sets of \(\CName1,\CName2\)
imply equal previous log--password sets: the run that guesses its own password logs it as \((p,\mathsf{true})\), and (Tot) ensures that its observation survives.
The second implication transfers this agreement to \(\CName3,\CName4\).
Matching guesses and attack choices preserve it through the round;
fresh reset keys let matched executions keep the same password
even with different secrets. This establishes both implications again.
At exit, the invariant gives the postcondition, including when
\(\Const n=0\).
\subsection{Recoverable Robustness}
\label{sec:case:recoverable}

\begin{figure}[t]
\footnotesize
\centering
\sbox{\RRbox}{\(
\Triple[v]{(\ExS{\phi}{\CName P}\top)\land(\ExS{\psi}{\CName D}\top)}{%
  \ProgTriple{%
    \begin{array}[t]{@{}l@{}}
      \HAt{\CName P}{}\\[0.2em]
      \PV{cost}:=0;\ \PV{j}:=1;\\
      \kw{while}\ (\PV{j}\le\Const m)\ \{\\
      \quad \Havoc{\pi[\PV{j}]};\\
      \quad \Assume{\Const{pre}(\PV{j})=\emptyset\Rightarrow\pi[\PV{j}]=\Const{\uppi}_0(\PV{j})};\\
      \quad \kw{assume}\ \forall p\in\Const{pre}(\PV{j}).\\
      \qquad \pi[\PV{j}]\ge\pi[p]+\Const{\ell}(p,\PV{j});\\
      \quad \PV{cost}:=\PV{cost}\\
      \qquad {}+\sum_{p\in\Const{pre}(\PV{j})}\Const{\upomega}(p,\PV{j})\,(\pi[\PV{j}]-\pi[p]);\\
      \quad \PV{j}:=\PV{j}+1\\
      \};\\
      \Assume{\PV{cost}\le\Const C}
    \end{array}}{%
    \begin{array}[t]{@{}l@{}}
      \HAt{\CName S}{}\\[0.2em]
      \PV{n}:=0;\ \PV{j}:=1;\\
      \kw{while}\ (\PV{j}\le\Const m)\ \{\\
      \quad \Havoc{\delta};\\
      \quad \kw{assume}\ \forall p\in\Const{pre}(\PV{j}).\,\delta(p)\le\Const{\Delta}\\
      \qquad {}\land(p\in\Const{tr}(\PV{j})\Rightarrow\delta(p)=0);\\
      \quad \PV{s}[\PV{j}]:=\delta;\\
      \quad \PV{n}:=\PV{n}+|\{p\in\Const{pre}(\PV{j})\mid\delta(p)>0\}|;\\
      \quad \Assume{\PV{n}\le\Const k};\\
      \quad \PV{j}:=\PV{j}+1\\
      \}
    \end{array}}{%
    \begin{array}[t]{@{}l@{}}
      \HAt{\CName D}{}\\[0.2em]
      \PV{dropped}:=0;\ \PV{late}:=0;\ \PV{j}:=1;\\
      \kw{while}\ (\PV{j}\le\Const m)\ \{\\
      \quad \Havoc{\pi[\PV{j}]};\ \Havoc{\PV{s}[\PV{j}]};\\
      \quad \Havoc{\PV{K}};\ \Assume{\PV{K}\subseteq\Const{tr}(\PV{j})};\\
      \quad \PV{dropped}:=\PV{dropped}+|\Const{tr}(\PV{j})\setminus \PV{K}|;\\
      \quad \PV{x}[\PV{j}]:=\max(\pi[\PV{j}],\\
      \qquad \max_{p\in\Const{dr}(\PV{j})\cup \PV{K}}(\PV{x}[p]+\Const{\ell}(p,\PV{j})+\PV{s}[\PV{j}](p)));\\
      \quad \IfThen{\PV{j}\in\Const W}{\PV{late}:=\max(\PV{late},\PV{x}[\PV{j}]-\pi[\PV{j}])};\\
      \quad \PV{j}:=\PV{j}+1\\
      \}
    \end{array}}}{%
  \ExS{\phi}{\CName P}\AllS{\chi}{\CName S}\ExS{\psi}{\CName D}
    \SV{\psi}{\pi}=\SV{\phi}{\pi}\land\SV{\psi}{\PV{s}}=\SV{\chi}{\PV{s}}
    \land\SV{\psi}{\PV{dropped}}\le\Const{\uplambda}_{\mathrm{drop}}\land\SV{\psi}{\PV{late}}\le\Const{\uplambda}_{\mathrm{late}}}
\)}%
\ifdim\wd\RRbox>\linewidth\resizebox{\linewidth}{!}{\usebox{\RRbox}}\else\usebox{\RRbox}\fi
\caption{Recoverable robustness of a timetable.
A maximum over an empty set is \(0\).
The entry update \(\Havoc{\pi[\PV j]}\) abbreviates
\(\Havoc{\PV t};\ \pi[\PV j]:=\PV t\), with a temporary natural-number
variable \(\PV t\). Likewise, \(\Havoc{\PV{s}[\PV j]}\) abbreviates
\(\Havoc{\delta};\ \PV{s}[\PV j]:=\delta\), where the temporary function
\(\delta:[1,\Const m]\to\mathbb N\) assigns delays to the activities
entering event \(\PV j\).}
\label{fig:case:recoverable}
\end{figure}

The timetable in \figref{fig:case:recoverable} extends
\exref{ex:recoverable-robustness} to a railway network.
Its \(\Const m\) events are numbered in topological order.
An activity \((p,j)\) is a ride or stop when
\(p\in\Const{dr}(j)\), and a passenger transfer when
\(p\in\Const{tr}(j)\); together these sets form
\(\Const{pre}(j)\). Each activity has minimum duration
\(\Const\ell(p,j)\in\mathbb N\) and nonnegative travel-time weight
\(\Const\upomega(p,j)\).

Time is measured in whole minutes. The planner \(\CName P\) chooses
scheduled event times \(\pi:[1,\Const m]\to\mathbb N\), fixing initial
departures at \(\Const\uppi_0\) and respecting minimum durations.
Its weighted travel cost must not exceed \(\Const C\).
The scenario \(\CName S\) fills a table of natural-number delays:
\(\PV{s}[j](p)\) records the delay on the activity from event \(p\)
to event \(j\). At iteration \(j\), it chooses the incoming delays
\(\delta:[1,\Const m]\to\mathbb N\) and stores that row with
\(\PV{s}[j]:=\delta\). Only entries with \(p\in\Const{pre}(j)\)
are used. Transfer delays are zero; each driving delay is at most
\(\Const\Delta\), and at most \(\Const k\) activities have positive delay.
The dispatcher \(\CName D\) chooses a timetable, a scenario, and the
transfers \(\PV K\) to keep. Its actual time \(\PV{x}[j]\) is the
maximum of the planned time and the arrival times of driving predecessors
and kept transfers, including their durations and delays.
It records the number of dropped transfers and the largest lateness at
events in \(\Const W\).
All times, durations, delays, costs, weights and counters are natural numbers.
Subtraction is truncated at zero: an early event contributes zero lateness,
while the planner's duration checks ensure nonnegative travel-time differences.

The postcondition expresses recoverable robustness
\cite{liebchenConceptRecoverableRobustness2009}, with recovery by delay
management~\cite{schobelIntegerProgrammingApproaches2007}.
One timetable within the travel-cost budget must work for every admissible
scenario. The dispatcher may adapt its transfer choices to that scenario,
matching both the chosen timetable and its delays while dropping at most
\(\Const{\uplambda}_{\mathrm{drop}}\) transfers and keeping lateness within
\(\Const{\uplambda}_{\mathrm{late}}\). The quantifier order
\(\exists\forall\exists\) fixes the plan independently of the scenario and
allows a different recovery execution for each scenario. The specification
permits offline recovery: the recovery witness may depend on the complete
scenario~\cite[p.~13]{liebchenConceptRecoverableRobustness2009}.
The precondition requires initial states only for the planner and dispatcher.

\begin{figure}[tb]
\centering
\begin{tikzpicture}[
  >=Stealth,
  event/.style={circle,draw,semithick,minimum size=6mm,inner sep=0pt,font=\small},
  connection/.style={event,fill=black!10},
  ride/.style={->,semithick},
  transfer/.style={->,semithick,dashed},
  role/.style={font=\scriptsize,inner sep=1pt}
]
  \node[event] (e1) at (0,0.9) {1};
  \node[event] (e2) at (0,-0.9) {2};
  \node[event] (e3) at (2.2,0.9) {3};
  \node[event] (e4) at (2.2,-0.9) {4};
  \node[connection] (e5) at (4.4,0) {5};
  \node[connection] (e6) at (6.6,0) {6};
  \node[connection] (e7) at (8.8,0) {7};
  \node[connection] (e8) at (11,0) {8};

  \node[role,below=2mm of e1] {depart};
  \node[role,below=2mm of e2] {depart};
  \node[role,below=2mm of e3] {arrive};
  \node[role,below=2mm of e4] {arrive};
  \node[role,below=2mm of e5] {depart};
  \node[role,below=2mm of e6] {arrive};
  \node[role,below=2mm of e7] {depart};
  \node[role,below=2mm of e8] {arrive};

  \draw[ride] (e1) -- node[above,font=\small] {\(A_1\): 10} (e3);
  \draw[ride] (e2) -- node[above,font=\small] {\(A_2\): 10} (e4);
  \draw[transfer] (e3) -- node[above,sloped,font=\small] {2} (e5);
  \draw[transfer] (e4) -- node[below,sloped,font=\small] {2} (e5);
  \draw[ride] (e5) -- node[above,font=\small] {\(B\): 20} (e6);
  \draw[transfer] (e6) -- node[above,font=\small] {3} (e7);
  \draw[ride] (e7) -- node[above,font=\small] {\(C\): 30} (e8);
\end{tikzpicture}
\caption{The eight-event railway network. Nodes identify departure and arrival
 events. Solid arrows are train rides, labelled by train and minimum duration
 in minutes; dashed arrows are passenger transfers, labelled by their minimum
 duration. Shaded events form \(\Const W=\{5,\dots,8\}\), where lateness is
 bounded. The layout is schematic.}
\label{fig:case:recoverable-network}
\end{figure}
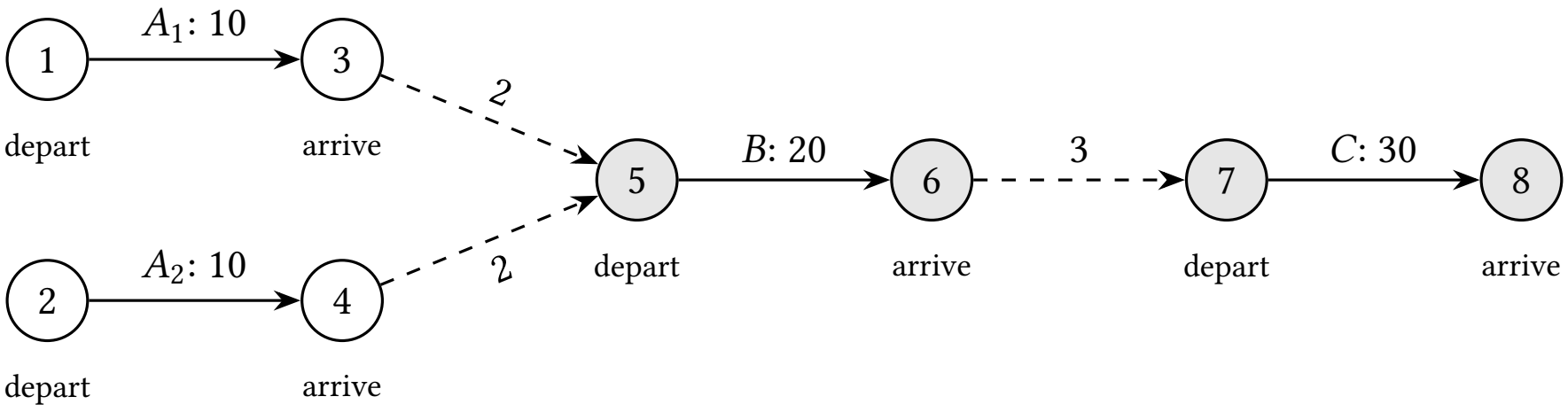

The proved instance is the eight-event network in
\figref{fig:case:recoverable-network}: two feeder trains \(A_1,A_2\)
connect to \(B\), which connects to \(C\). Only the displayed activities
occur, and \(\Const\ell\) is zero off these edges.
The remaining constants are \(\Const m=8\),
\(\Const\upomega=1\), \(\Const\uppi_0=0\), \(\Const C=85\),
\(\Const\Delta=8\), \(\Const k=1\), \(\Const{\uplambda}_{\mathrm{drop}}=1\),
\(\Const W=\{5,\dots,8\}\), and \(\Const{\uplambda}_{\mathrm{late}}=4\).

The proof applies \rname{WhileSyncTot} (\figref{fig:derived-loop-rules})
to advance all three loops in lockstep, with \(A_m\triangleq(m=(1,1,1))\).
A planner witness \(\phi\) follows the reference timetable
\[
  (\pi^*(1),\ldots,\pi^*(8))\triangleq(0,0,10,10,12,36,39,73)
\]
It adds four minutes of buffer to the rides of \(B\) and \(C\) and
has cost \(85\). The decreasing variant
\(\Const m+1-\SV{\phi}{\PV j}\) guarantees that this planner execution
reaches the end of the loop.

For this reference timetable, no fixed choice of kept feeder transfers
handles every scenario. Keeping both makes \(B\) eight minutes late when
one feeder is delayed by eight; a fixed single drop fails when the other
feeder is delayed by eight; dropping both exceeds the one-transfer budget.

The invariant retains the same \(\exists\forall\exists\) structure after
each round: the planner follows the reference timetable, and every scenario
prefix has a matching dispatcher prefix. At stage \(t\in\mathbb N\), all
executions have processed the first \(t\) events; event variables \(p\)
range over \(1,\dots,\Const m\).
The reference cost after \(t\) events is \(c_t\), with
\((c_0,\ldots,c_8)\triangleq(0,0,0,10,20,24,48,51,85)\) and
\(c_t\triangleq85\) for \(t>8\). The invariant is
\[
\begin{aligned}
I_t\triangleq{}&
  \bigl(\AllS{\xi}{\CName P}\SV{\xi}{\PV j}=t+1\bigr)
  \land\bigl(\AllS{\xi}{\CName S}\SV{\xi}{\PV j}=t+1\bigr)
  \land\bigl(\AllS{\xi}{\CName D}\SV{\xi}{\PV j}=t+1\bigr)
\\
&{}\land\ExS{\phi}{\CName P}\Bigl[
  \bigl(\forall p\le t.\ \SV{\phi}{\pi}[p]=\pi^*(p)\bigr)
  \land\SV{\phi}{\PV{cost}}=c_t
\\
&\quad{}\land\AllS{\chi}{\CName S}\ExS{\psi}{\CName D}\Bigl[
  \SV{\psi}{\PV{dropped}}\le1
  \land\SV{\psi}{\PV{late}}\le4
\\
&\qquad{}\land\bigl(t<5\Rightarrow\SV{\psi}{\PV{dropped}}=0\bigr)
  \land\bigl(t=4\Rightarrow\SV{\psi}{\PV x}[3]\le14\lor\SV{\psi}{\PV x}[4]\le14\bigr)
\\
&\qquad{}\land\Bigl(\forall p\le t.\
  \SV{\psi}{\pi}[p]=\SV{\phi}{\pi}[p]
  \land\SV{\psi}{\PV s}[p]=\SV{\chi}{\PV s}[p]
\\
&\qquad\qquad{}\land
  \bigl(p\le2\Rightarrow\SV{\psi}{\PV x}[p]=0\bigr)
  \land\bigl(3\le p\le4\Rightarrow\SV{\psi}{\PV x}[p]\le10+8\SV{\chi}{\PV n}\bigr)
\\
&\qquad\qquad{}\land
  \bigl(5\le p\Rightarrow\SV{\psi}{\PV x}[p]\le\pi^*(p)+4\SV{\chi}{\PV n}\bigr)
  \Bigr)\Bigr]\Bigr]
\end{aligned}
\]
The prefix equalities tie the three components together: the dispatcher
matches the planner's scheduled times and the scenario's delays on every
processed event. Its execution may depend on the scenario, while the
planner follows the same reference timetable across all scenarios.
\rname{WhileSyncTot} preserves this relation one event at a time.

The transfer conditions explain how to extend the dispatcher witness.
No transfer has been dropped before event \(5\). Since at most one
activity is delayed, at least one feeder arrives by time \(14\); the
dispatcher can keep that connection and drop at most the other one.
The time bounds ensure that the four-minute buffers protect the later
transfer to \(C\). Each transfer choice in this proof uses only the prefix
processed so far. At loop exit, the prefix equalities cover all events,
and the bounds on dropped transfers and lateness give the postcondition.

\end{document}